\documentclass[letterpaper,twocolumn]{article}
\ifdefined\pdfsuppressptexinfo\pdfsuppressptexinfo=-1\fi

\makeatletter
\newcommand\tpl@vglue{%
  \bigskipamount .7\baselineskip \@plus .7\baselineskip
  \medskipamount\bigskipamount     \divide\medskipamount\tw@
  \smallskipamount\medskipamount   \divide\smallskipamount\tw@
  \abovedisplayskip\medskipamount
  \belowdisplayskip\abovedisplayskip
  \abovedisplayshortskip\abovedisplayskip
  \advance\abovedisplayshortskip -1\abovedisplayskip
  \belowdisplayshortskip\abovedisplayshortskip
  \advance\belowdisplayshortskip 1\smallskipamount
  \jot\baselineskip \divide\jot 4\relax}
\renewcommand\normalsize{\@setfontsize\normalsize{9}{11}\tpl@vglue
  \let\@listi\@listI}
\renewcommand\small{\@setfontsize\small{8}{10}\tpl@vglue}
\renewcommand\footnotesize{\@setfontsize\footnotesize{7}{8}\tpl@vglue
  \def\@listi{\topsep\smallskipamount \parsep\z@skip \itemsep\z@skip}}
\renewcommand\scriptsize{\@setfontsize\scriptsize{6}{7}}
\renewcommand\tiny{\@setfontsize\tiny{5}{6}}
\renewcommand\large{\@setfontsize\large{10}{12}\tpl@vglue}
\renewcommand\Large{\@setfontsize\Large{10.95}{13}\tpl@vglue}
\renewcommand\LARGE{\@setfontsize\LARGE{12}{14}}
\renewcommand\huge{\@setfontsize\huge{14.4}{17}}
\renewcommand\Huge{\@setfontsize\Huge{17.28}{20}}
\@maxdepth\maxdepth
\def\@floatboxreset{\reset@font\normalsize\global\@minipagefalse\centering}
\makeatother
\normalsize

\usepackage{microtype}
\usepackage{amsmath}
\usepackage[numbers,sort&compress]{natbib}
\PassOptionsToPackage{hyphens}{url}
\usepackage[bookmarksnumbered,unicode,hidelinks]{hyperref}
\usepackage{graphicx}
\usepackage{xcolor}

\usepackage[paperwidth=8.5in,paperheight=11in,includeheadfoot,
            head=13pt,headsep=14pt,foot=12pt,
            top=57pt,bottom=73pt,left=54pt,right=54pt,
            columnsep=2pc,marginparwidth=2pc,heightrounded]{geometry}

\usepackage{iftex}
\ifPDFTeX
  \input{glyphtounicode}
  \pdfglyphtounicode{f_f}{FB00}
  \pdfglyphtounicode{f_f_i}{FB03}
  \pdfglyphtounicode{f_f_l}{FB04}
  \pdfglyphtounicode{f_i}{FB01}
  \pdfglyphtounicode{t_t}{0074 0074}
  \pdfglyphtounicode{f_t}{0066 0074}
  \pdfglyphtounicode{T_h}{0054 0068}
  \usepackage{cmap}
\fi
\usepackage[T1]{fontenc}
\usepackage[tt=false,type1=true]{libertine}
\usepackage[varqu]{zi4}
\usepackage[libertine]{newtxmath}

\usepackage{caption}
\usepackage{float}
\usepackage{array}
\usepackage{booktabs}
\usepackage{tabularx}
\usepackage{enumitem}
\usepackage{balance}
\usepackage[most]{tcolorbox}
\usepackage{orcidlink}

\makeatletter
\clubpenalty\@M \@clubpenalty\clubpenalty
\widowpenalty\@M \brokenpenalty\@M
\predisplaypenalty\@M \postdisplaypenalty\z@
\renewcommand\footnoterule{\kern-3pt \hrule width 4pc \kern 2.6pt}
\fussy \hfuzz 1pt \vfuzz 1pt
\def\@listI{\leftmargin\leftmargini
  \labelwidth\leftmargini \advance\labelwidth-\labelsep
  \listparindent\z@ \topsep 1.92499pt \@plus 1.92499pt
  \parsep\z@skip \itemsep\z@skip}
\let\@listi\@listI
\@listi
\def\@listii{\leftmargin\leftmarginii
  \labelwidth\leftmarginii \advance\labelwidth-\labelsep
  \topsep\z@skip \parsep\z@skip \itemsep\z@skip}
\def\@listiii{\leftmargin\leftmarginiii
  \labelwidth\leftmarginiii \advance\labelwidth-\labelsep
  \topsep\z@skip \parsep\z@skip \itemsep\z@skip}
\renewcommand\labelitemi{$\m@th\bullet$}

\renewcommand\labelitemiii{$\m@th\ast$}

\newcommand\tpl@ragged{\@rightskip\@flushglue \rightskip\@rightskip
  \leftskip\z@skip \parindent\z@}
\renewcommand\section{\@startsection{section}{1}{\z@}%
  {-.75\baselineskip \@plus -2\p@ \@minus -.2\p@}{.25\baselineskip}%
  {\bfseries\Large\tpl@ragged}}
\renewcommand\subsection{\@startsection{subsection}{2}{\z@}%
  {-.75\baselineskip \@plus -2\p@ \@minus -.2\p@}{.25\baselineskip}%
  {\bfseries\Large\tpl@ragged}}
\renewcommand\subsubsection{\@startsection{subsubsection}{3}{\z@}%
  {-.5\baselineskip \@plus -2\p@ \@minus -.2\p@}{-3.5\p@}%
  {\sffamily\itshape}}
\renewcommand\paragraph{\@startsection{paragraph}{4}{\parindent}%
  {-.5\baselineskip \@plus -2\p@ \@minus -.2\p@}{-3.5\p@}%
  {\itshape}}
\providecommand\bibfield[2]{#2}
\providecommand\bibinfo[2]{#2}
\providecommand\natexlab[1]{#1}
\providecommand\showarticletitle[1]{#1}
\providecommand\shownote[1]{#1}
\providecommand\showURL[1]{#1}
\providecommand\showISBNx[1]{\unskip}
\providecommand\showISSN[1]{\unskip}
\providecommand\showeprint[2][arxiv]{arXiv:\href{https://arxiv.org/abs/#2}{#2}}

\let\tpl@runtitle\@empty
\let\tpl@runauthor\@empty
\DeclareRobustCommand\shorttitle[1]{\gdef\tpl@runtitle{#1}}
\DeclareRobustCommand\shortauthors[1]{\gdef\tpl@runauthor{#1}}
\def\ps@tplfirst{\let\@mkboth\@gobbletwo
  \let\@oddhead\@empty \let\@evenhead\@empty
  \def\@oddfoot{\normalfont\footnotesize\hfil\thepage\hfil}%
  \let\@evenfoot\@oddfoot}
\def\ps@tplrunning{\let\@mkboth\@gobbletwo
  \def\@oddhead{\normalfont\sffamily\footnotesize
    \tpl@runtitle\hfil\tpl@runauthor}%
  \let\@evenhead\@oddhead
  \def\@oddfoot{\normalfont\footnotesize\hfil\thepage\hfil}%
  \let\@evenfoot\@oddfoot}
\let\tpl@authors\@empty
\let\tpl@affiliations\@empty
\let\tpl@firstpagenote\@empty
\let\tpl@abstract\@empty
\let\tpl@concepts\@empty
\let\tpl@keywords\@empty
\let\tpl@lastgeneral\@empty
\renewcommand\author[1]{\gdef\tpl@authors{#1}}
\DeclareRobustCommand\affiliations[1]{\gdef\tpl@affiliations{#1}}
\DeclareRobustCommand\firstpagenote[1]{\gdef\tpl@firstpagenote{#1}}
\DeclareRobustCommand\keywords[1]{\gdef\tpl@keywords{#1}}
\RenewDocumentEnvironment{abstract}{+b}{\long\gdef\tpl@abstract{#1}}{}
\DeclareRobustCommand\authorname[3]{\mbox{#1\textsuperscript{#2}\kern 1.5pt\orcidlink{#3}}}
\DeclareRobustCommand\affil[2]{\mbox{\textsuperscript{#1}#2}}
\DeclareRobustCommand\mail[1]{\mbox{\href{mailto:#1}{\nolinkurl{#1}}}}
\DeclareRobustCommand\ccsdesc[2][100]{\tpl@ccs#1~#2~~\@nil}
\def\tpl@ccs#1~#2~#3~#4\@nil{%
  \def\@tempa{#2}%
  \ifx\@tempa\tpl@lastgeneral
    \g@addto@macro\tpl@concepts{; }%
  \else
    \ifx\tpl@concepts\@empty\else\g@addto@macro\tpl@concepts{; }\fi
    \g@addto@macro\tpl@concepts{\textbullet\ \textbf{#2}}%
    \def\@tempb{#3}%
    \ifx\@tempb\@empty\else
      \g@addto@macro\tpl@concepts{ $\rightarrow$\ }%
    \fi
    \gdef\tpl@lastgeneral{#2}%
  \fi
  \ifnum#1>499 \g@addto@macro\tpl@concepts{\textbf{#3}}%
  \else\ifnum#1>299 \g@addto@macro\tpl@concepts{\textit{#3}}%
  \else \g@addto@macro\tpl@concepts{#3}\fi\fi}
\newcommand\tpl@titleblock{%
  \begingroup
    \centering
    \setbox\z@\hbox{\Huge\bfseries\@title}%
    \@tempdima\wd\z@
    \ifdim\@tempdima>\textwidth
      \divide\@tempdima\tw@ \advance\@tempdima 4em
      \ifdim\@tempdima>\textwidth \@tempdima\textwidth \fi
    \else
      \@tempdima\textwidth
    \fi
    \parbox[t]{\@tempdima}{\centering\Huge\bfseries\@title\par}\par
    \vskip 17pt
    {\LARGE\baselineskip 17pt \tpl@authors\par}%
    \vskip 11pt
    {\normalsize \tpl@affiliations\par}%
    \vskip 20.4pt
  \endgroup}
\newcommand\tpl@note[1]{%
  \insert\footins{\reset@font\footnotesize
    \interlinepenalty\interfootnotelinepenalty
    \splittopskip\footnotesep \splitmaxdepth\dp\strutbox
    \floatingpenalty\@MM
    \hsize\columnwidth \@parboxrestore
    \noindent\raggedright \rule\z@\footnotesep\ignorespaces
    #1\@finalstrut\strutbox\par}}
\renewcommand\maketitle{%
  \ifx\tpl@runtitle\@empty \global\let\tpl@runtitle\@title \fi
  \hypersetup{pdftitle={\@title}}%
  \twocolumn[\tpl@titleblock]%
  \thispagestyle{tplfirst}%
  \global\@topnum\z@ \global\@botnum\z@
  \ifx\tpl@firstpagenote\@empty\else
    \tpl@note{\tpl@firstpagenote}%
  \fi
  \ifx\tpl@abstract\@empty\else
    \phantomsection\addcontentsline{toc}{section}{\abstractname}%
    \section*{\abstractname}\tpl@abstract\par
  \fi
  \ifx\tpl@concepts\@empty\else
    \section*{CCS Concepts}\noindent\tpl@concepts.\par
  \fi
  \ifx\tpl@keywords\@empty\else
    \if@firstcolumn \newpage \fi
    \section*{Keywords}\noindent\tpl@keywords\par
  \fi}
\DeclareRobustCommand\Description[2][]{\ignorespaces}
\AtEndDocument{\balance}
\makeatother

\tcbset{
  takeawaystyle/.style={
    colback=gray!5!white,
    colframe=gray!75!black,
    fonttitle=\bfseries\itshape,
    title={#1},
    attach boxed title to top left={xshift=2mm, yshift=-3mm},
    boxed title style={
      colframe=white,
      boxrule=0mm,
      boxsep=1mm,
    },
    enhanced,
    boxrule=0.5mm,
    top=3mm,
  },
}

\newcommand{\fail}{\textsc{Fail}}

\hypersetup{
  pdflang={en},
  pdfdisplaydoctitle=true,
  pdfauthor={Sebastian Raubitzek, Ammara Zamir, David Schmidt, Philip K\"onig, Paolo Falcarin, Claudio Lucchese, Kevin Mallinger, Sebastian Schrittwieser},
  pdfkeywords={code obfuscation, reverse engineering, large language models, code complexity, CatBoost, explainable machine learning, SHAP}}

\begin{document}

\title{Predicting LLM Deobfuscation Failure from Structural Code Complexity}

\author{%
  \authorname{Sebastian Raubitzek}{1,\textasteriskcentered}{0000-0003-2206-9263},
  \authorname{Ammara Zamir}{2,\textasteriskcentered}{0000-0002-3111-8066},
  \authorname{David Schmidt}{3}{0009-0009-0119-1068},
  \authorname{Philip K\"onig}{1}{0009-0006-7361-6430},\\
  \authorname{Paolo Falcarin}{2}{0000-0003-1933-5348},
  \authorname{Claudio Lucchese}{2}{0000-0002-2545-0425},
  \authorname{Kevin Mallinger}{1}{0000-0002-3031-505X},
  \authorname{Sebastian Schrittwieser}{1,3}{0000-0003-2115-2022}}
\affiliations{%
  \affil{1}{SBA Research, Vienna, Austria}\quad
  \affil{2}{Ca' Foscari University of Venice, Venice, Italy}\quad
  \affil{3}{University of Vienna, Vienna, Austria}}
\firstpagenote{%
  \textsuperscript{\textasteriskcentered}Sebastian Raubitzek and Ammara Zamir
  contributed equally to this work.\\
  E-mail: \mail{sraubitzek2@sba-research.org}, \mail{ammara.zamir@unive.it}}
\shortauthors{Raubitzek et al.}

\begin{abstract}
 Large language models (LLMs) are increasingly used for reverse engineering native binaries, raising concerns about the effectiveness of code obfuscation against automated analysis. Existing studies have evaluated how successfully LLMs reconstruct obfuscated programs, but provide limited insight into the structural properties associated with deobfuscation failure. In this work, we investigate whether structural code-complexity measurements can help predict when LLM-based deobfuscation fails, before a reverse-engineering attempt is performed.

We reuse a benchmark of C programs protected with single and layered Tigress transformations and combine the recorded deobfuscation outcomes with complexity measurements derived from the corresponding code samples. We formulate deobfuscation failure prediction as a binary classification problem using 56 structural features and train a CatBoost classifier using the deobfuscation outcomes obtained with Binary Ninja (Binja). We perform 1,000 repeated stratified train/test splits. Since failed deobfuscations form the minority class, we apply ADASYN followed by custom balanced sampling only to the training data, while keeping the test data unchanged.

For the Binary Ninja setting, the dataset contains 12,372 samples, of which 27.06\% correspond to failed deobfuscation attempts. The classifier achieves a mean balanced accuracy of 0.8660, failure recall of 0.8215, and failure PR-AUC of 0.8786. We further use SHAP analysis to identify the structural features and value ranges associated with successful and failed deobfuscation.

Our findings show that, within the evaluated benchmark, structural code complexity provides useful information for predicting LLM deobfuscation outcomes, allowing us to study resistance at the level of individual protected programs rather than relying only on the obfuscation techniques applied. Failed deobfuscation, and thus higher resistance, is associated with code and decision logic concentrated in single large functions, many conditional statements and compound conditions, few explicit loops, and few parameters per function.

\end{abstract}



\maketitle

\section{Introduction}
Code obfuscation transforms programs while preserving their intended behavior to make analysis more difficult. It is used to protect intellectual property in Man-at-the-End settings and to hinder malware analysis. Classical work characterizes obfuscation in terms of properties such as potency, resilience, and stealth from the perspective of human and automated analysis~\cite{collberg1997taxonomy,collberg1998manufacturing,nagra2009surreptitious}. Tigress provides a broad set of source-level control-flow, data, function, and anti-analysis transformations that can also be applied in layers~\cite{collberg2025tigress}.

Recent work has examined the use of LLMs for code analysis, decompilation, and reverse engineering~\cite{fang:2024:llm_code_analysis,tan:2024:llm4decompile,tian:2026:decompilebench,beste:2025:llm_deobfuscation}. The benchmark reused in this paper evaluates an LLM-based reverse-engineering pipeline on obfuscated native binaries using Binary Ninja (Binja), and measures both syntactic and semantic reconstruction success~\cite{llmreverse2026}. The results show high reconstruction rates for many binaries, while selected transformations and layered combinations remain more difficult to reconstruct.

The aggregate benchmark results do not show whether the resistance of an individual program can be predicted from measurable structural properties of the protected code. This is important because programs protected with the same obfuscation technique may have different structural characteristics and may not be equally difficult to reconstruct. Previous work shows that obfuscation changes characteristic code-structure patterns and that complexity metrics can be used for obfuscation detection and attribution~\cite{schrittwieser2023modeling,raubitzek_obfuscation_1,raubitzek_obfuscation_2}. Layered transformations can further modify or conceal structural patterns introduced by earlier transformations. However, it remains unclear whether these complexity measurements can also predict the success or failure of LLM-based deobfuscation (RQ1) and which properties are associated with it (RQ2). We therefore combine structural complexity measurements with the deobfuscation outcomes of the existing benchmark and use explainable machine learning to investigate this relationship.

We formulate a binary classification task in which class 0 represents \emph{LLM deobfuscation failure} and class 1 represents successful deobfuscation. The input consists only of complexity features derived from the protected sample, while the target is obtained from strict semantic execution tests of the reconstructed program. The task is therefore not to identify which obfuscation was applied. Instead, we examine whether the measured structural properties of a protected program contain sufficient information to predict whether the LLM-based reverse-engineering pipeline reconstructs its behavior correctly, i.e., \textit{can an LLM reconstruct and deobfuscate it or not?}

The central question of this paper is which properties of code prevent LLMs from deobfuscating it. Our study addresses the following research questions:
\begin{itemize}
    \item \textbf{RQ1:} To what extent can structural code-complexity metrics predict LLM deobfuscation failure?
    \item \textbf{RQ2:} Which structural complexity metrics contribute most strongly to predictions of failure, and which feature-value regimes particularly lead to unsuccessful reconstruction and deobfuscation by an LLM?
\end{itemize}

Our contributions are:
\begin{itemize}

\item We formulate LLM deobfuscation failure prediction as a supervised learning problem, linking structural complexity measurements of protected programs to their semantic reconstruction outcomes.

\item We evaluate the relationship between structural complexity and deobfuscation outcomes across repeated experiments, while accounting for class imbalance.

\item We use Explainable AI (XAI) to identify the structural features and value ranges associated with successful and failed LLM deobfuscation. This explains which aspects of code complexity contribute most to the predictions and which feature-value ranges the model associates with failure/successful code-protection.

\item We propose a feature-prioritization analysis based on importance, specificity, and stability to identify structural properties that could guide future research on improving resistance to LLM-assisted reverse engineering.

\end{itemize}

Overall, our results show that structural code complexity provides useful information for predicting LLM deobfuscation outcomes, with consistent predictive performance across repeated experiments.

To facilitate reproducibility and support future research, we publicly release our analysis code and dataset: {\Urlmuskip=0mu plus 1mu minus 1mu\relax\url{https://anonymous.4open.science/r/Predicting-LLM-Deobfuscation-Failure-C656/}}.

\section{Background and Related Work}
In this section, we discuss related work on code obfuscation and deobfuscation, machine learning for obfuscation analysis, LLM-based reverse engineering, and code complexity metrics.

\subsection{Code Obfuscation and Deobfuscation}
Obfuscation preserves the semantics of a program while increasing the effort required for analysis. Foundational taxonomies describe transformations using properties such as potency, resilience, and stealth~\cite{collberg1997taxonomy,collberg1998manufacturing,nagra2009surreptitious}. Tigress implements source-level transformations including flattening, opaque predicates, virtualization, literal encoding, function transformations, and anti-analysis mechanisms~\cite{collberg2025tigress}. Mixed Boolean-Arithmetic (MBA) obfuscation rewrites simple expressions into functionally equivalent combinations of arithmetic and Boolean operations, whose complexity can be increased through equality saturation~\cite{koenig:2026:samba}. Previous deobfuscation work uses static, dynamic, symbolic, and synthesis-based methods to recover program semantics after such transformations have been applied~\cite{yadegari:2015:deobfuscation,menguy:2021:deobfuscation,shoshitaishvili2016state}.

\subsection{Machine Learning for Obfuscation Analysis}
Previous work has formulated obfuscation detection and attribution as classification problems. Salem et al. use metadata and machine-learning features to identify obfuscated programs~\cite{salem2016metadata}. Jiang et al. represent function-level control-flow graphs with graph neural networks~\cite{JIANG2021102953}, while Conti et al. use deep learning to detect obfuscation in Android applications~\cite{CONTI2022103311}. Raitsis et al. compare classical machine-learning models for the detection and classification of obfuscated code~\cite{a18020054}. Studies based on structural code measurements show that unobfuscated, singly obfuscated, and layered samples can be distinguished and that one transformation can cover structural patterns introduced by another~\cite{schrittwieser2023modeling,raubitzek_obfuscation_2}. Related work based on grayscale image representations of binary code further shows that compact numerical representations retain information that can be used for machine-learning-based obfuscation attribution~\cite{raubitzek_obfuscation_1}.

Banescu et al.~\cite{banescu2017predicting} use machine
learning to predict the resilience of obfuscated programs
against symbolic-execution attacks. Their approach uses
program features to estimate the time required for
deobfuscation. More recently, Greco et
al.~\cite{greco2024explainable} investigate explainable
machine learning for detecting obfuscation in binary
software.
Our prediction target differs from these studies. We do not infer \emph{which} obfuscation was applied. We predict whether an LLM fails to reconstruct the behavior of a protected binary. The obfuscation type therefore contributes structural variation to the samples but is not used as the prediction label.

\subsection{LLMs for Reverse Engineering}
Recent studies investigate the use of LLMs for binary reasoning, decompilation, code analysis, and deobfuscation~\cite{fang:2024:llm_code_analysis,tan:2024:llm4decompile,tian:2026:decompilebench,beste:2025:llm_deobfuscation}. Chen et al. evaluate LLM-based deobfuscation of JavaScript~\cite{chen:2025:jsdeobsbench}.
Choi et al.~\cite{choi2026deobfuscation} propose
LLM4DOBF, an automated approach for deobfuscating
programs protected by different transformations,
including complex and layered obfuscation.
Hu et al.~\cite{hu2026binarydeobfuscation} introduce BinDeObfBench to evaluate LLM-based binary deobfuscation across different protection transformations, instruction set architectures, and optimization levels. Their study examines LLM reconstruction capabilities under different conditions. Tkachenko and Erdogan~\cite{tkachenko2026ollvm}
examine the resilience of OLLVM-protected programs~\cite{junod:2015:ollvm} against LLM deobfuscation using structural complexity measurements and functional correctness tests. Native binaries present additional challenges because compilation removes identifiers and type information and replaces structured control flow with lower-level representations. The benchmark used in our study evaluates native C binaries protected by Tigress and gives the LLM tool access to Binary Ninja~\cite{llmreverse2026}. Rather than benchmarking reverse-engineering capability directly, we use static structural measurements to predict whether reconstruction succeeds or fails.

\begin{table}[t]
\caption{Structural features used for predicting LLM deobfuscation failure.}
\label{tab:features}
\centering
\small
\setlength{\tabcolsep}{3pt}

\begin{tabularx}{\linewidth}{
    X
    >{\raggedright\arraybackslash}p{5cm}
}\toprule
\textbf{Feature family} & \textbf{Variables}
\tabularnewline
\midrule

Cyclomatic complexity &
\texttt{\detokenize{ccn_mean}},
\texttt{\detokenize{ccn_median}},
\texttt{\detokenize{ccn_std}},
\texttt{\detokenize{ccn_min}},
\texttt{\detokenize{ccn_max}}
\tabularnewline

Function size (NLOC) &
\texttt{\detokenize{function_nloc_mean}},
\texttt{\detokenize{function_nloc_median}},
\texttt{\detokenize{function_nloc_std}},
\texttt{\detokenize{function_nloc_min}},
\texttt{\detokenize{function_nloc_max}}
\tabularnewline

Function tokens &
\texttt{\detokenize{function_tokens_mean}},
\texttt{\detokenize{function_tokens_median}},
\texttt{\detokenize{function_tokens_std}},
\texttt{\detokenize{function_tokens_min}},
\texttt{\detokenize{function_tokens_max}}
\tabularnewline

Function parameters &
\texttt{\detokenize{parameter_count_total}},
\texttt{\detokenize{parameters_mean}},
\texttt{\detokenize{parameters_median}},
\texttt{\detokenize{parameters_std}},
\texttt{\detokenize{parameters_min}},
\texttt{\detokenize{parameters_max}}
\tabularnewline

Function length &
\texttt{\detokenize{function_length_mean}},
\texttt{\detokenize{function_length_median}},
\texttt{\detokenize{function_length_std}},
\texttt{\detokenize{function_length_min}},
\texttt{\detokenize{function_length_max}}
\tabularnewline

Halstead &
\texttt{\detokenize{halstead_length}},
\texttt{\detokenize{halstead_vocab}},
\texttt{\detokenize{halstead_volume}},
\texttt{\detokenize{halstead_distinct_operators}},
\texttt{\detokenize{halstead_distinct_operands}},
\texttt{\detokenize{halstead_total_operators}},
\texttt{\detokenize{halstead_total_operands}}
\tabularnewline

Program size &
\texttt{\detokenize{physical_lines}},
\texttt{\detokenize{nonempty_lines}},
\texttt{\detokenize{blank_lines}},
\texttt{\detokenize{preprocessor_lines}},
\texttt{\detokenize{comment_only_lines_approx}},
\texttt{\detokenize{characters}},
\texttt{\detokenize{bytes_utf8}}
\tabularnewline

Control flow and logical &
\texttt{\detokenize{keyword_if_count}},
\texttt{\detokenize{keyword_else_count}},
\texttt{\detokenize{keyword_for_count}},
\texttt{\detokenize{keyword_while_count}},
\texttt{\detokenize{keyword_do_count}},
\texttt{\detokenize{keyword_switch_count}},
\texttt{\detokenize{keyword_case_count}},
\texttt{\detokenize{keyword_goto_count}},
\texttt{\detokenize{keyword_return_count}},
\texttt{\detokenize{keyword_break_count}},
\texttt{\detokenize{keyword_continue_count}},
\texttt{\detokenize{logical_and_count}},
\texttt{\detokenize{logical_or_count}},
\texttt{\detokenize{ternary_question_count}}
\tabularnewline

Structural nesting &
\texttt{\detokenize{max_brace_nesting}},
\texttt{\detokenize{avg_open_brace_nesting}}
\tabularnewline

\bottomrule
\end{tabularx}
\end{table}

\subsection{Complexity Metrics as Structural Features}
We use the same family of structural code metrics as in earlier work on obfuscation analysis. Halstead metrics describe operator and operand structure~\cite{halstead1977elements}; McCabe cyclomatic complexity measures the number of independent paths through a control-flow graph~\cite{mccabe1976complexity}; and control-flow and logical counts capture branching and conditional structures. In the final experiment, we use 56 variables to describe the structure of each protected program, as listed in Table~\ref{tab:features}. These variables cover cyclomatic complexity, function size, token counts, parameters, function length, Halstead measures, program size, control-flow and logical constructs, and code nesting. For several properties, we use the mean, median, standard deviation, minimum, and maximum to capture differences across functions rather than using a single value for the whole program. Only these structural measurements are used as model inputs. Information such as the decompiler, LLM, obfuscation type, experiment identifiers, and execution results is not used as input to the classifier. The feature extraction builds on earlier complexity-based obfuscation studies~\cite{schrittwieser2023modeling,raubitzek2025obfuscation, raubitzek_obfuscation_2}, while the prediction labels come from the previously constructed LLM reverse-engineering benchmark~\cite{llmreverse2026}.

\section{Dataset Construction}
In this section, we introduce the reverse-engineering benchmark that provides the deobfuscation outcomes, the prediction target, and the structural complexity features.

\subsection{Base LLM Reverse-Engineering Benchmark}
We reuse the program corpus and obfuscation configurations from the LLM reverse-engineering benchmark~\cite{llmreverse2026}. The benchmark contains 40 C programs augmented with a hidden backdoor condition. This allows the evaluation to distinguish semantic reconstruction of the complete program from an output that reproduces only the expected algorithm. In the original benchmark, each source program is processed by Tigress, compiled with GCC at \texttt{-O3}, and stripped. The benchmark includes an unobfuscated baseline, individual obfuscation configurations, and ordered pairs of distinct obfuscation configurations. The order of the two transformations is retained because different orders can produce structurally different protected programs.

For each reconstructed program, the benchmark evaluates syntactic correctness and runtime behavior. Semantic success requires all functional tests and the backdoor test to pass. A reconstruction that passes only part of the test suite is treated as a failure. We use this strict execution-based criterion because the classifier predicts whether the reconstructed program passes all functional tests and the backdoor test of the benchmark. Passing these tests does not formally prove that the reconstruction is semantically equivalent to the original program.

After joining the structural measurements with the LLM evaluation results, the Binary Ninja dataset contains 12,421 samples, including 740 one-layer samples and 11,681 two-layer samples. For the Binary Ninja dataset used in the main analysis, 49 had to be removed because the semantic execution result (\texttt{exe\_pass}) is unavailable. These consist of one one-layer sample and 48 two-layer samples, leaving 12,372 samples: 739 one-layer and 11,633 two-layer samples. The 56 structural variables are complete for all remaining samples, so no additional samples are removed because of missing structural measurements.

\begin{figure*}[!ht]
    \centering
    \includegraphics[width=\textwidth]{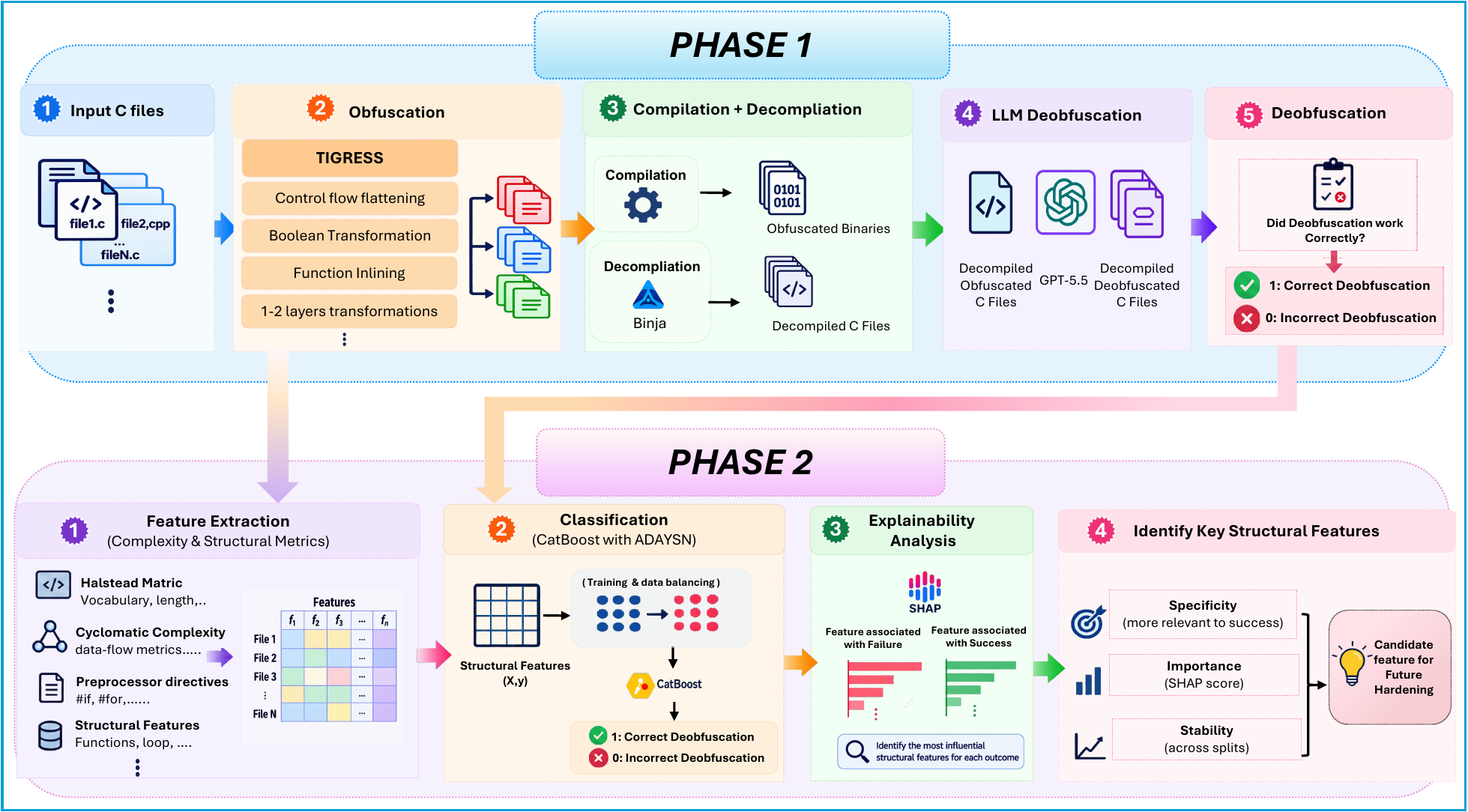}
    \Description{Diagram of the workflow in two phases. Phase 1 shows the benchmark steps from the input C files over obfuscation, compilation, decompilation and LLM deobfuscation to the test of the result. Phase 2 shows feature extraction, classification, explainability analysis and the identification of structural features.}
    \caption{Overview of the two-phase workflow. Phase~1 represents the existing LLM reverse-engineering benchmark, which provides the deobfuscation outcomes. Phase~2 presents our approach, combining structural complexity measurements with these outcomes to predict deobfuscation failure and explain the predictions using Explainable AI (XAI).}
    \label{fig:framework}
\end{figure*}

\subsection{Prediction Target}
For binary classification, we define
\begin{equation}
 \resizebox{0.99\columnwidth}{!}{$\displaystyle y_i = \begin{cases}
 0, & \text{if the LLM reconstruction fails strict semantic execution},\\
 1, & \text{if all functional and backdoor tests pass}.
 \end{cases}$}
\end{equation}
The security-relevant minority class is therefore represented by class 0. Recall for the failure class can then be interpreted directly as the fraction of resistant samples identified by the classifier.

The benchmark contains several reverse-engineering settings. The primary setting in our analysis uses GPT-5.5 through Codex with Binary Ninja (Binja) and medium reasoning effort. Binja is used as the main decompiler setting for the classification experiments. The original benchmark also includes selected one-layer experiments with extra-high reasoning effort and with symbols retained. For the two-layer obfuscation experiments, medium reasoning effort is used.

\subsection{Structural Complexity Features}
For every protected sample, we calculate the structural metrics with an extraction approach that builds on earlier complexity-based obfuscation studies~\cite{schrittwieser2023modeling,raubitzek_obfuscation_2}. The metrics are derived from the obfuscated C source code and describe program size, function structure, control flow, operator and operand characteristics, and structural nesting. Correlated metrics are retained because the analysis focuses on the structural measurements used by the classifier rather than on sparse feature selection. SHAP analysis is then used to examine how these structural features contribute to the classifier's predictions. The 56 structural variables are grouped into nine feature families in Table~\ref{tab:features}. Definitions of all individual variables are provided in Appendix~\ref{app:feature-definitions}.

\section{Methodology}

Figure~\ref{fig:framework} presents the complete workflow of this study in two connected phases. Phase~1 represents the existing reverse-engineering benchmark, in which the input C programs are protected using single and two-layer Tigress transformations and compiled into obfuscated binaries. The binaries are analyzed using Binary Ninja to obtain decompiled representations, which are provided to GPT-5.5 for deobfuscation. The reconstructed programs are then evaluated using the benchmark tests, producing the outcome for each sample: class 1 for successful deobfuscation and class 0 for failed deobfuscation. These outcomes provide the prediction labels used in Phase~2.
In Phase~2, structural and complexity features are extracted from the corresponding protected programs. These measurements capture properties such as Halstead metrics, cyclomatic complexity, program and function structure, pre-processor directives, control-flow constructs, loops, parameters, and structural nesting. The extracted features are combined with the Phase~1 outcome labels to form the classification dataset. The data are repeatedly divided into training and test partitions, with ADASYN and class balancing applied only to the training data. CatBoost is then trained to predict whether deobfuscation succeeds or fails, while the unchanged test data are used for evaluation. Finally, SHAP-based explainability analysis is used to determine which structural features are associated with failure and success. Their importance, specificity, and stability across repeated splits are then analyzed to identify the structural properties that could guide future research on improving resistance to LLM-assisted reverse engineering.

\subsection{Repeated Classification Protocol}
Our principal classifier is CatBoost~\cite{CatBoost_OG1}. We use CatBoost version 1.2.10 without task-specific hyperparameter tuning. This setup tests whether the relationship between structural complexity and deobfuscation failure can be learned without optimizing the classifier specifically for this benchmark. The model uses the \texttt{MultiClass} loss with a maximum of 1,000 boosting iterations. A stratified internal validation split of 20\% of the training partition is used for early stopping on the \texttt{MultiClass} loss, with a patience of 100 rounds. The selected number of iterations is then used to train the final model on the complete training set. For each experiment, the CatBoost random seed matches the corresponding train/test split seed. Training is performed on CPU using all available threads, with verbose output and CatBoost file writing disabled. All remaining parameters use the default values of CatBoost 1.2.10.

We evaluate the model across 1,000 repeated stratified train/test splits. The test partition of each split holds 20\% of the samples (2,475 samples), and the split index from 0 to 999 serves as its random seed. Each split preserves the original class ratio. All pre-processing steps, including class rebalancing, are applied only to the training partition. The test partition remains unchanged and therefore preserves the original class distribution. We report the mean and standard deviation of the performance metrics across the 1,000 test splits.

Multiple obfuscated variants originate from the same base source program. Since the completed experiment uses sample-level stratified train/test splits, structurally related variants may appear in both the training and test sets. We did not perform a separate group-aware evaluation. We therefore interpret the reported results as sample-level generalization and discuss the lack of source-program grouping as a limitation.

\subsection{Class Imbalance}
LLM failures are expected to occur less frequently than successful reconstructions.
Therefore, we re-balance the training data. ADASYN creates additional minority-class samples in regions where these samples are less common~\cite{he2008adasyn}. It is applied only to the training data after each train/test split. We use the imbalanced-learn implementation with five nearest neighbors and its default sampling strategy. The implementation applies ADASYN directly to the numeric feature values without an additional scaling step. After ADASYN, we retain 90\% of the post-ADASYN minority samples and randomly select the same number of majority samples, producing a balanced 1:1 training set. The internal validation split used for early stopping is drawn from this rebalanced training set and can therefore contain synthetic samples. It is used only to select the number of boosting iterations, and the test partition remains unchanged. Since ADASYN generates samples by interpolating between numerical feature values, some synthetic samples may not
correspond to measurements from real C programs. Therefore, we cannot guarantee that all generated samples represent valid source programs. These samples are used only within the training partition to increase the representation of failed deobfuscation cases. The final performance is evaluated on the unchanged test data, which contain only original benchmark samples.

\subsection{Evaluation Metrics}
Accuracy alone does not describe performance on an imbalanced failure class. We therefore report accuracy, balanced accuracy, precision, recall, F1, Matthews correlation coefficient (MCC), ROC-AUC, and average precision/PR-AUC. Recall for \fail{} measures the fraction of resistant samples the classifier identifies, while precision quantifies how many predicted failures are correct. We also aggregate confusion matrices over all repeated splits.

\begin{figure}[ht]
    \centering
    \includegraphics[width=0.90\linewidth]{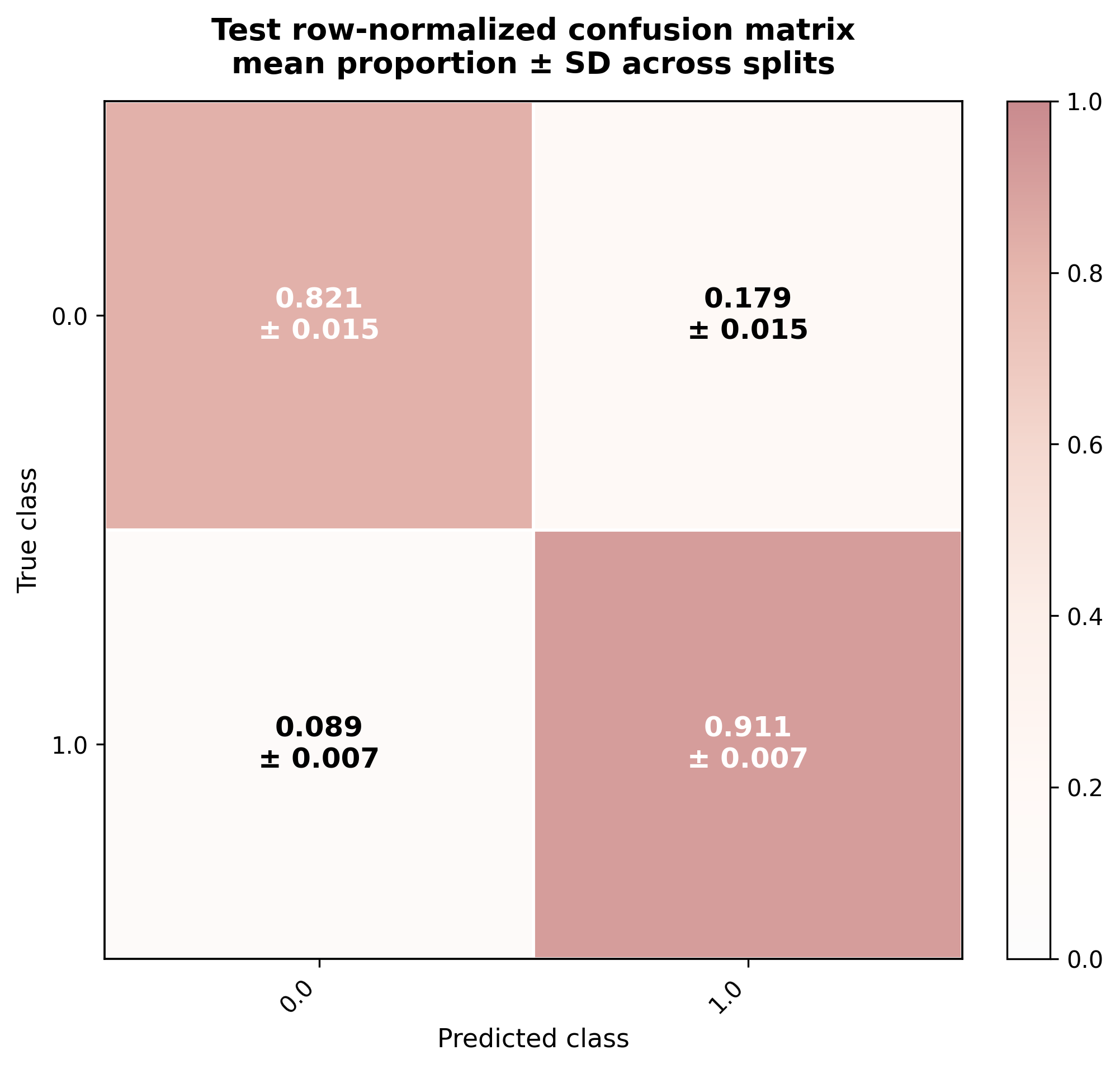}
    \Description{Confusion matrix with row-normalized mean values. Failed deobfuscations are predicted as failure in 0.821 and as success in 0.179 of the cases. Successful deobfuscations are predicted as failure in 0.089 and as success in 0.911 of the cases.}
    \caption{Relative confusion matrix for deobfuscation outcome prediction over 1000 train/test runs.}
    \label{fig:relative-confusion}
\end{figure}

Figure~\ref{fig:relative-confusion} presents the confusion matrix for deobfuscation outcome prediction. The diagonal values correspond to correct predictions, while the off-diagonal values indicate incorrectly classified samples. Overall, the model performs well for both classes, although successful deobfuscation cases are identified more reliably than failures. Even so, the model is still able to detect a large portion of the failures. Across 1,000 test splits, the mean recall for failed deobfuscations is 0.8215, indicating that approximately 82\% of failures are correctly identified. This suggests that the outcome of LLM deobfuscation is not completely random with respect to program structure. Instead, the structural properties of the protected programs provide useful signals that help distinguish cases where the LLM succeeds from those where it fails. This result motivates the following explainability analysis, where we examine which structural features contribute most to these predictions.

\subsection{Explainability and Complexity Regimes}
We use SHAP for global and local explanations of the tree ensemble~\cite{lundberg2017unified,lundberg2018consistent}. For each split, SHAP values are calculated on held-out samples with the native SHAP implementation of CatBoost. These values are additive contributions to the raw class scores of the model, which the softmax function converts into class probabilities. In the two-class model, the SHAP value of a feature for the failure class is the negated value for the success class. Global feature importance is measured by the mean absolute SHAP value over 1,000 randomly selected held-out samples per split. Feature ranks and SHAP magnitudes are then aggregated across the repeated splits rather than taken from a single fitted model.

In addition to feature rankings, we analyze \emph{complexity regimes}. For the most influential metrics, we estimate the empirical relationship between the feature value and its SHAP contribution to the \fail{} class. A regime is reported only if it remains stable across a substantial fraction of splits and contains sufficient test samples. This avoids interpreting isolated tree thresholds as general boundaries for deobfuscation resistance.

For each quantile bin, we compute the median failure-oriented SHAP contribution separately for each represented split. We define a bin as failure-associated when at least 80\% of the represented splits have a positive median SHAP contribution, the pooled median failure-oriented SHAP contribution is also positive, and the bin contains at least 20 held-out observations. Adjacent qualifying bins are merged and reported as a single failure regime. Because the test partitions of different splits overlap, the held-out observations in a bin can include repeated appearances of the same benchmark sample. The reported regimes therefore describe intervals with consistently positive failure-oriented SHAP contributions. They are model-based associations and not validated thresholds for an increased empirical failure rate.

\section{Results}
\subsection{RQ1: Predictability of LLM Deobfuscation Failure}

The original Binja dataset is imbalanced, with 27.06\% of samples labeled as failure (class 0) and 72.94\% as success (class 1). Across the 1,000 test splits, CatBoost showed stable predictive performance, with a mean accuracy of 0.8864 and balanced accuracy of 0.8660. Performance on the failure class was also consistent, with a recall of 0.8215 and a PR-AUC of 0.8786. This is substantially above the failure prevalence of 27.06\%, which represents the PR-AUC baseline. The relatively small variation across splits suggests that a small number of favorable train/test partitions does not drive the result. The complete results, including the corresponding standard deviations and additional evaluation metrics, are reported in Table~\ref{tab:main-results}.

\begin{table}[t]
\caption{Repeated-test performance of CatBoost using Binary Ninja.}
\label{tab:main-results}
\centering
\small
\setlength{\tabcolsep}{3pt}
\begin{tabularx}{\linewidth}{Xc}
\toprule
\textbf{Metric} & \textbf{Binary Ninja (Mean $\pm$ SD)} \\
\midrule
Accuracy          & $0.8864 \pm 0.0060$ \\
Balanced accuracy & $0.8660 \pm 0.0077$ \\
Precision (Fail)  & $0.7733 \pm 0.0139$ \\
Recall (Fail)     & $0.8215 \pm 0.0151$ \\
F1 (Fail)         & $0.7965 \pm 0.0104$ \\
MCC               & $0.7186 \pm 0.0144$ \\
ROC-AUC           & $0.9393 \pm 0.0050$ \\
PR-AUC (Fail)     & $0.8786 \pm 0.0089$ \\
\bottomrule
\end{tabularx}
\end{table}

These results show that structural complexity features provide useful information for predicting LLM deobfuscation failure. The classifier achieves performance above the majority-class accuracy baseline and the failure-prevalence baseline for PR-AUC, indicating that the measured structural properties help distinguish successful and failed deobfuscation attempts. These results describe sample-level prediction within the evaluated benchmark, in which obfuscated variants of the same 40 base programs can occur in both the training and the test partition. Generalization to unseen source programs was not evaluated.

\begin{tcolorbox}[takeawaystyle={Takeaway RQ1},breakable]
\begin{itemize}[leftmargin=*]
    \item Structural code-complexity metrics predict LLM deobfuscation failure within the evaluated benchmark.
    \item The classifier reaches a mean balanced accuracy of 0.8660, a failure recall of 0.8215, and a failure PR-AUC of 0.8786 at a failure prevalence of 27.06\%.
    \end{itemize}
\end{tcolorbox}

\begin{table}[t]
\caption{Most influential complexity features for predicting deobfuscation failure.}
\label{tab:shap}
\centering
\small
\setlength{\tabcolsep}{3pt}

\begin{tabularx}{\linewidth}{
    X
    >{\raggedleft\arraybackslash}p{1.0cm}
    >{\raggedleft\arraybackslash}p{1.0cm}
    >{\raggedleft\arraybackslash}p{2.35cm}
}\toprule
\textbf{Feature} &
\textbf{Mean $|$SHAP$|$} &
\textbf{Median rank} &
\textbf{Failure-associated regime} \\
\midrule

\texttt{preprocessor\_lines}
& 0.2473 & 1 & 61--424 \\

\texttt{keyword\_if\_count}
& 0.1517 & 3 & 11--44 \\

\texttt{logical\_and\_count}
& 0.1476 & 3 & 19--3,112 \\

\texttt{function\_tokens\_std}
& 0.1288 & 4 & 401--947,354 \\

\texttt{function\_tokens\_max}
& 0.1106 & 6 & 1,119--$3.1\times10^{6}$ \\

\texttt{keyword\_while\_count}
& 0.1106 & 6 & 1--4 \\

\texttt{parameters\_mean}
& 0.1085 & 7 & 0.76--1.00; 1.11--1.14 \\

\texttt{function\_tokens\_mean}
& 0.1007 & 8 & 171--313,086 \\

\texttt{ccn\_max}
& 0.0941 & 9 & 24--971 \\

\texttt{parameters\_max}
& 0.0906 & 9 & 6--21 \\

\bottomrule
\end{tabularx}
\end{table}

\begin{figure*}[t]
    \centering
    \includegraphics[width=1.5\columnwidth]{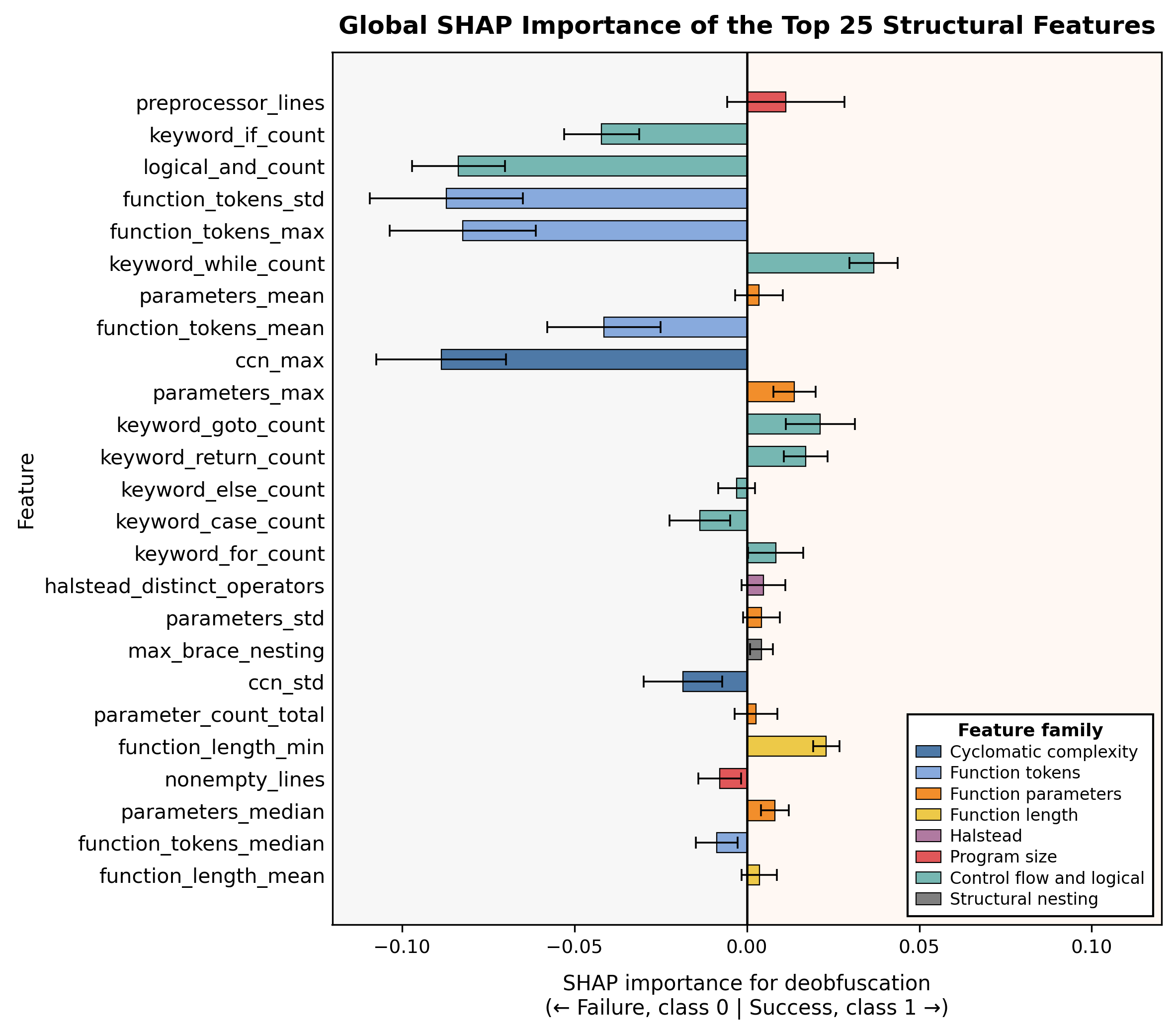}
    \Description{Horizontal bar chart of the 25 features with the highest SHAP importance. Bars to the left mark features that are more important for failed deobfuscation, and bars to the right mark features that are more important for successful deobfuscation. Error bars show the standard deviation across splits.}
    \caption{Global class-conditioned SHAP importance of the top 25 structural features.}
    \label{fig:global-shap}
\end{figure*}

\subsection{RQ2: Structural Conditions Associated with Failure}
Results are reported in Table~\ref{tab:shap} and Figure~\ref{fig:global-shap}. We observe that \texttt{preprocessor\_lines} is the most influential feature, with a mean absolute SHAP value of 0.2473 and a median rank of 1 across the 1,000 test splits. It is followed by \texttt{keyword\_if\_count} and\linebreak \texttt{logical\_and\_count}, both with a median rank of 3. Other highly ranked features describe function-token variation, loop structure, function parameters, and cyclomatic complexity. The mean absolute SHAP value measures how strongly a feature contributes to the model's predictions, regardless of whether it supports failure or success.
Figure~\ref{fig:global-shap} provides a class-conditioned view of the top 25 features. Each bar shows the difference \(S_j-F_j\) between the mean absolute SHAP values on successful and on failed test samples (Section~\ref{sec:hardening-priority}), and the error bars show its standard deviation across splits. Features on the left are relatively more important for deobfuscation failure (class 0), while features on the right are relatively more important for successful deobfuscation (class 1). The figure shows that the most relevant features are distributed across different structural families, rather than being concentrated in a single type of metric.

{\emergencystretch=3em\relax The largest differences in favor of failed samples occur for \texttt{ccn\_\allowbreak max}, \texttt{function\_\allowbreak tokens\_\allowbreak std}, \texttt{logical\_\allowbreak and\_\allowbreak count}, and \texttt{function\_\allowbreak tokens\_\allowbreak max}, followed by \texttt{keyword\_\allowbreak if\_\allowbreak count} and \texttt{function\_\allowbreak tokens\_\allowbreak mean}. These features contribute more strongly to the predictions for samples that the LLM failed to deobfuscate than to those for successful samples. The largest differences in favor of successful samples occur for \texttt{keyword\_\allowbreak while\_\allowbreak count}, \texttt{function\_\allowbreak length\_\allowbreak min}, \texttt{keyword\_\allowbreak goto\_\allowbreak count}, and \texttt{keyword\_\allowbreak return\_\allowbreak count}. For \texttt{preprocessor\_\allowbreak lines}, the difference is small and its error bar includes zero, so this feature is about equally important for both outcomes.\par}

\begin{figure*}[t]
    \centering
    \includegraphics[width=1.5\columnwidth]{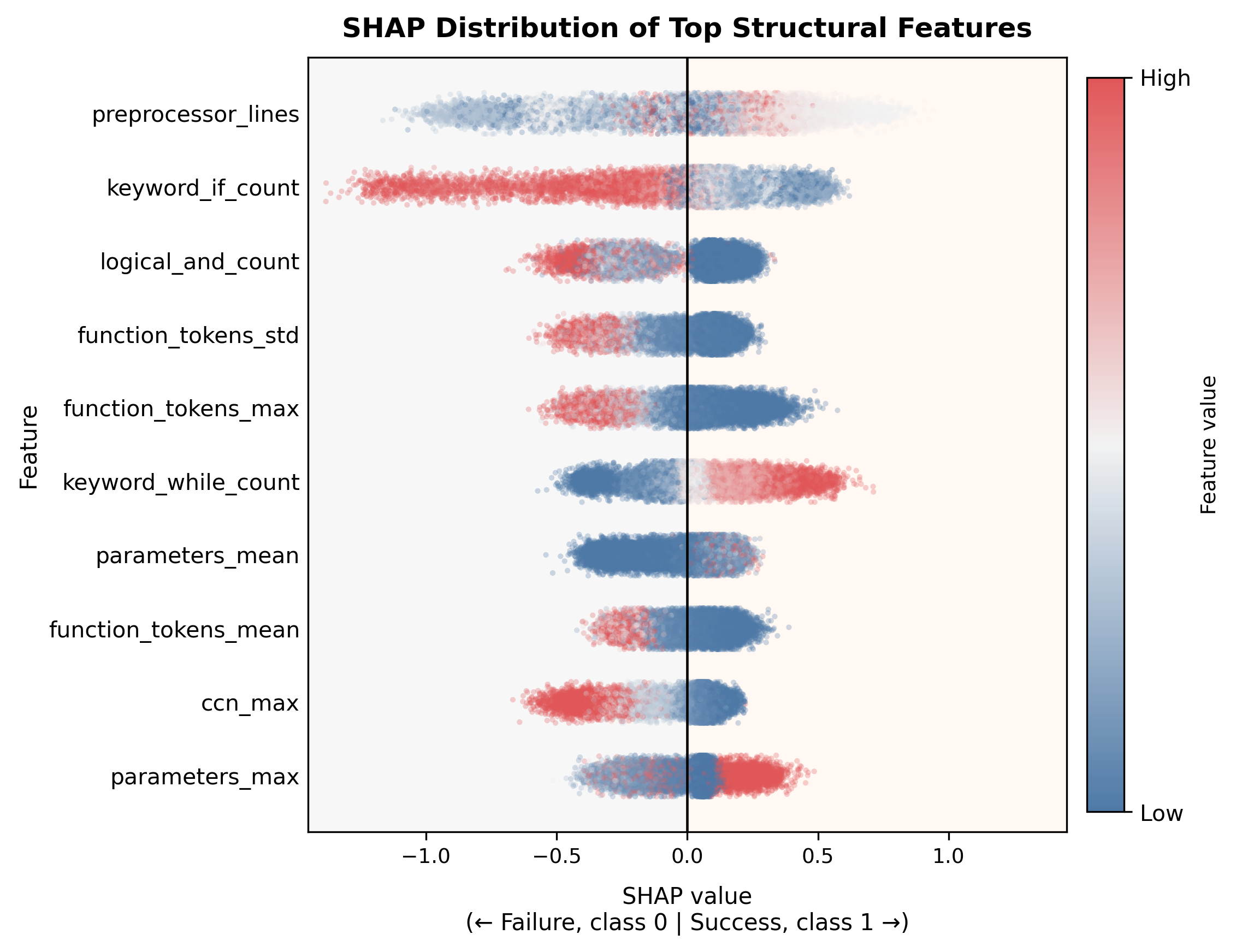}
    \Description{SHAP value distributions of the ten most important features. Each point is one sample, its horizontal position is the SHAP value, and its color shows the feature value from low to high.}
    \caption{SHAP distribution of the top structural features.}
    \label{fig:shap-beeswarm}
\end{figure*}

To examine how individual features affect the prediction, Fig.~\ref{fig:shap-beeswarm} shows the SHAP contributions of the most important structural features for deobfuscation failure. Each point represents a sample, and its position on the horizontal axis indicates the contribution of that feature to the prediction. The plotted values refer to the success class. Negative SHAP values indicate a contribution toward failure (class 0), while positive values indicate a contribution toward success (class 1). This helps us understand how different feature values influence the model's predictions.

Figure~\ref{fig:shap-beeswarm} and the regimes in Table~\ref{tab:shap} show consistent directions for most of the top features. High values of \texttt{keyword\_\allowbreak if\_\allowbreak count}, \texttt{logical\_\allowbreak and\_\allowbreak count}, \texttt{function\_\allowbreak tokens\_\allowbreak std}, \texttt{function\_\allowbreak tokens\_\allowbreak max}, \texttt{function\_\allowbreak tokens\_\allowbreak mean}, and \texttt{ccn\_\allowbreak max} shift the predictions toward failure, whereas low values mostly shift them toward success. The corresponding failure-associated regimes cover programs with 11 to 44 \texttt{if} statements, 19 to 3,112 logical AND operators, a largest function of 1,119 to about 3.1 million lexical tokens, a mean function size of 171 to 313,086 tokens, a standard deviation of function sizes of 401 to 947,354 tokens, and a maximum cyclomatic complexity of 24 to 971. For \texttt{keyword\_\allowbreak while\_\allowbreak count} and \texttt{parameters\_\allowbreak mean}, the direction is reversed. Programs with one to four \texttt{while} loops and programs with a mean of 0.76 to 1.00 or 1.11 to 1.14 parameters per function fall into failure-associated regimes, whereas higher values shift the predictions toward success. The remaining two features do not show a single direction. Low values of \texttt{preprocessor\_\allowbreak lines} appear mainly on the failure side, and intermediate and high values on the success side. For \texttt{parameters\_\allowbreak max}, the highest values shift the predictions toward success, while the failure-associated regime covers intermediate values of 6 to 21 parameters.

The SHAP analysis is interpreted as an analysis of association rather than causation. Within the fitted model and the observed benchmark distribution, a SHAP contribution indicates how a feature value shifts the raw class score of the model. This score is monotonically related to the estimated probability of LLM failure, but a SHAP value is not an additive change in this probability. It does not show that changing the corresponding software metric causes the LLM to fail.

\begin{figure*}[t]
    \centering
    \includegraphics[width=0.70\linewidth]{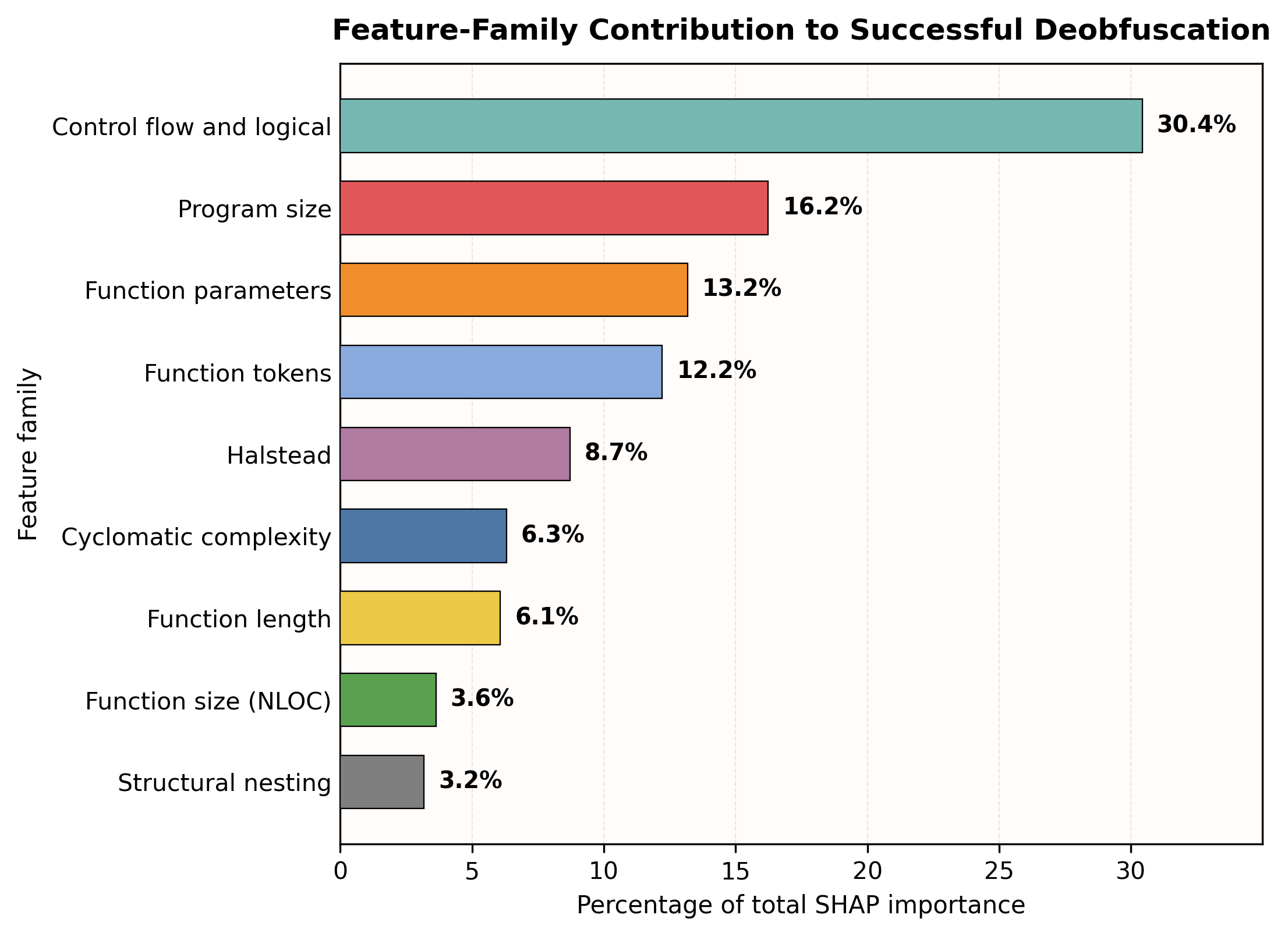}
    \Description{Horizontal bar chart with the share of the total SHAP importance per feature family. Control flow and logical 30.4\%, program size 16.2\%, function parameters 13.2\%, function tokens 12.2\%, Halstead 8.7\%, cyclomatic complexity 6.3\%, function length 6.1\%, function size 3.6\%, structural nesting 3.2\%.}
    \caption{Feature-family contribution to successful LLM deobfuscation.}
    \label{fig:family-bar}
\end{figure*}

Figure~\ref{fig:family-bar} shows the contributions of different structural feature families to successful LLM deobfuscation (class 1). The individual complexity metrics are grouped into families, such as function structure, control flow, program size, and Halstead metrics. This allows us to examine which types of structural information are more important for predicting successful deobfuscation, rather than focusing only on individual features. The results also provide the basis for the feature-priority analysis discussed in Section~\ref{sec:hardening-priority}.

Control-flow and logical features account for the largest share of this importance (30.4\%), followed by program size (16.2\%), function parameters (13.2\%), and function tokens (12.2\%), while function size (3.6\%) and structural nesting (3.2\%) contribute least. Because Figure~\ref{fig:family-bar} aggregates the importance on successful samples, the features with negative differences in Figure~\ref{fig:global-shap} provide the corresponding view for failed samples.

\begin{tcolorbox}[takeawaystyle={Takeaway RQ2},breakable]
\begin{itemize}[leftmargin=*]
    \item The strongest contributions to the predictions of failure come from \texttt{preprocessor\_\allowbreak lines}, \texttt{keyword\_\allowbreak if\_\allowbreak count}, and \texttt{logical\_\allowbreak and\_\allowbreak count}.
    \item The classifier associates failure with high values of \texttt{keyword\_\allowbreak if\_\allowbreak count}, \texttt{logical\_\allowbreak and\_\allowbreak count}, \texttt{ccn\_\allowbreak max}, and the function-token features, and with low values of \texttt{keyword\_\allowbreak while\_\allowbreak count} and \texttt{parameters\_\allowbreak mean}.
    \item For the code, these values mean many decisions and compound conditions, one function that is much larger than the others and has many execution paths, and few explicit loops and few parameters per function.
    \end{itemize}
\end{tcolorbox}

\section{Discussion}
\subsection{From Obfuscation Labels to Resistance Regimes}
Obfuscation evaluations commonly compare techniques using average protection across samples. Our formulation instead operates at the level of individual binaries. Two binaries protected by the same transformation can differ in their structural characteristics and in their reverse-engineering difficulty. A complexity-based classifier can identify structural conditions associated with failure across the evaluated benchmark samples. The current evaluation does not show whether these relationships hold within individual obfuscation configurations or are partly explained by transformation-specific failure rates.

\subsection{Prioritizing Structural Features for LLM Deobfuscation Resistance}
\label{sec:hardening-priority}

The previous SHAP analysis shows that different structural features contribute differently to successful and failed LLM deobfuscation. However, a high SHAP importance alone does not necessarily mean that a feature should receive the highest priority for future hardening. A feature may be important for both successful and failed cases, or its importance may vary considerably across the evaluation splits. Therefore, we further rank the structural features using three properties: their importance for successful deobfuscation, their relative importance for success compared with failure, and the stability of this difference across the repeated splits.

Let \(S_j\) and \(F_j\) denote the mean absolute SHAP value of feature \(j\) over the held-out samples with observed success (class 1) and observed failure (class 0), respectively, averaged over the repeated splits. We first calculate two values: how important the feature is for successful deobfuscation and how specific this importance is to successful cases:

\begin{equation}
I_j =
\frac{S_j}{\max_k S_k},
\qquad
D_j =
\frac{\max(S_j-F_j,0)}
{S_j+F_j+\epsilon},
\label{eq:priority-components}
\end{equation}

where \(I_j\) is the normalized success importance, \(D_j\) is the success specificity, and \(\epsilon\) is a small constant used to avoid division by zero.

We then measure how stable the difference between successful and failed cases is across the repeated splits:

\begin{equation}
R_j =
\frac{|S_j-F_j|}
{|S_j-F_j|+\sigma_j+\epsilon},
\label{eq:priority-stability}
\end{equation}

where \(\sigma_j\) is the standard deviation of this difference across splits. Larger \(R_j\) values indicate a more stable relationship. The three components are combined into a single feature-priority score:

\begin{equation}
P_j = I_j D_j R_j.
\label{eq:feature-priority}
\end{equation}

Thus, a feature receives a high priority only when it is important for successful de-obfuscation, more specific to successful cases, and stable across the repeated splits.

Because the nine feature families contain different numbers of features, we calculate the family priority using the mean feature-priority score:

\begin{equation}
P_f =
\frac{1}{|f|}
\sum_{j\in f} P_j,
\label{eq:family-priority}
\end{equation}

where \(|f|\) is the number of features in family \(f\). The family scores are normalized by the largest observed value, so that the highest-ranked family receives a score of \(1.0\). For interpretation, ranks 1--3 are labeled High, ranks 4--6 Medium, and ranks 7--9 Lower priority.

Table~\ref{tab:hardening-priority} reports the resulting family ranking together with the three score components and the highest-priority features in each family. For each family, the columns Imp., Spec., and Stab. report the mean of \(S_j\), \(D_j\), and \(R_j\) over the features of the family. The normalized importance \(I_j\) is used only to calculate \(P_j\).

\begin{table*}[t]
\centering
\caption{Structural feature priorities for LLM deobfuscation resistance. Representative features are the features with the highest $P_j$ in each family. In families with fewer than three positive scores, they include features with $P_j=0$, for example \texttt{ccn\_max} and \texttt{function\_tokens\_std}, which are more important for failed than for successful samples (Figure~\ref{fig:global-shap}).}
\label{tab:hardening-priority}

\small
\setlength{\tabcolsep}{3pt}

\begin{tabularx}{\linewidth}{lX
c c c r c
>{\raggedright\arraybackslash}p{8.5cm}}
\toprule
\textbf{Rank} &
\textbf{Feature family} &
\textbf{Imp.} &
\textbf{Spec.} &
\textbf{Stab.} &
\textbf{Priority} &
\textbf{Level} &
\textbf{Representative features} \\
\midrule

1 & Function length
& 0.0329 & 0.0630 & 0.4825 & \textbf{1.000} & High
& \texttt{\detokenize{function_length_min}},
  \texttt{\detokenize{function_length_mean}},
  \texttt{\detokenize{function_length_max}} \\

2 & Control flow and logical
& 0.0589 & 0.0367 & 0.4301 & \textbf{0.962} & High
& \texttt{\detokenize{keyword_while_count}},
  \texttt{\detokenize{keyword_goto_count}},
  \texttt{\detokenize{keyword_return_count}} \\

3 & Function parameters
& 0.0595 & 0.0436 & 0.4063 & \textbf{0.636} & High
& \texttt{\detokenize{parameters_max}},
  \texttt{\detokenize{parameters_median}},
  \texttt{\detokenize{parameters_std}} \\

4 & Structural nesting
& 0.0431 & 0.0651 & 0.5825 & \textbf{0.547} & Medium
& \texttt{\detokenize{avg_open_brace_nesting}},
  \texttt{\detokenize{max_brace_nesting}} \\

5 & Program size
& 0.0628 & 0.0159 & 0.3150 & \textbf{0.166} & Medium
& \texttt{\detokenize{preprocessor_lines}},
  \texttt{\detokenize{blank_lines}},
  \texttt{\detokenize{bytes_utf8}} \\

6 & Halstead
& 0.0338 & 0.0187 & 0.1892 & \textbf{0.091} & Medium
& \texttt{\detokenize{halstead_distinct_operators}},
  \texttt{\detokenize{halstead_total_operands}},
  \texttt{\detokenize{halstead_volume}} \\

7 & Function tokens
& 0.0662 & 0.0073 & 0.6456 & \textbf{0.013} & Lower
& \texttt{\detokenize{function_tokens_min}},
  \texttt{\detokenize{function_tokens_std}},
  \texttt{\detokenize{function_tokens_mean}} \\

8 & Cyclomatic complexity
& 0.0342 & 0.0039 & 0.4491 & \textbf{0.00046} & Lower
& \texttt{\detokenize{ccn_min}},
  \texttt{\detokenize{ccn_max}},
  \texttt{\detokenize{ccn_std}} \\

9 & Function size (NLOC)
& 0.0197 & 0.0000 & 0.3384 & \textbf{0.000} & Lower
& \texttt{\detokenize{function_nloc_mean}},
  \texttt{\detokenize{function_nloc_max}},
  \texttt{\detokenize{function_nloc_std}} \\

\bottomrule
\end{tabularx}
\end{table*}

Table~\ref{tab:hardening-priority} highlights a clear shift from general feature importance to features that are more useful for resistance-oriented hardening. The table reports the importance (Imp.), specificity (Spec.), and stability (Stab.) of each feature family, together with its overall priority score and ranking. A higher priority score indicates that the feature family is more important for predicting successful deobfuscation, with greater specificity and stability across the repeated experiments. Function length, control-flow and logical features, and function parameters emerge as the strongest candidates because they contain the features with the highest scores \(P_j\). The family means in the columns Imp., Spec., and Stab. do not determine the ranking on their own, because \(P_f\) averages the feature-level products \(P_j\). Structural nesting, for example, has higher means than function length in all three columns and still ranks fourth.

The ranking also shows that high SHAP importance alone is not sufficient. Some families, such as Function tokens and Program size, contribute strongly to the model but are less specific to successful de-obfuscation, which lowers their hardening priority. At the feature level, the most relevant candidates include \texttt{keyword\_while\_count}, \texttt{function\_length\_min}, \texttt{keyword\_goto\_count},
\texttt{parameters\_max}, and \texttt{keyword\_return\_count}.

For function tokens, cyclomatic complexity, and function size (NLOC), the specificity is close to zero because most of their features are at least as important for failed as for successful samples. These families therefore characterize failed rather than successful deobfuscation (Section~\ref{sec:failure-properties}).

These results therefore point to function structure, control-flow organization, and parameter structure as the most promising areas for future hardening experiments. The ranking should be interpreted as a prioritization of candidate intervention points rather than as causal evidence that changing these features will directly prevent LLM deobfuscation.

\subsection{Structural Properties Linked to Deobfuscation Failure}
\label{sec:failure-properties}

The SHAP analysis identifies the structural properties that the classifier associates with failed LLM deobfuscation. Three results point to the same properties: the failure-associated regimes in Table~\ref{tab:shap}, the direction of the contributions in Figure~\ref{fig:shap-beeswarm}, and the features whose importance is concentrated on failed samples in Figure~\ref{fig:global-shap}. Table~\ref{tab:failure-properties} summarizes these properties and their interpretation in terms of code structure. The properties describe associations within the fitted model and the evaluated benchmark, not causal effects.

\begin{table*}[t]
\caption{Structural properties associated with LLM deobfuscation failure, derived from Table~\ref{tab:shap} and Figures~\ref{fig:global-shap} and~\ref{fig:shap-beeswarm}. Ranges are the failure-associated regimes of Table~\ref{tab:shap}. Features marked with an asterisk are more important for failed than for successful samples in Figure~\ref{fig:global-shap} but have no reported regime.}
\label{tab:failure-properties}
\centering
\small
\setlength{\tabcolsep}{3pt}
\begin{tabularx}{\linewidth}{
l
>{\raggedright\arraybackslash}p{6cm}
X}
\toprule
\textbf{Property} &
\textbf{Indicators and failure-associated ranges} &
\textbf{Interpretation} \\
\midrule
One dominant large function
& \texttt{function\_tokens\_max} (1,119--$3.1\times10^{6}$), \texttt{function\_tokens\_std} (401--947,354), \texttt{function\_tokens\_mean} (171--313,086)
& Much of the code that must be reconstructed lies in one function that is much larger than the others. \\
Many paths in one function
& \texttt{ccn\_max} (24--971), \texttt{ccn\_std}*
& At least one function has many independent execution paths. \\
Many decisions
& \texttt{keyword\_if\_count} (11--44), \texttt{keyword\_case\_count}*
& Many branch conditions must be reproduced exactly. \\
Compound conditions
& \texttt{logical\_and\_count} (19--3,112)
& Single decisions combine several sub-conditions. \\
Few explicit loops
& \texttt{keyword\_while\_count} (1--4)
& Little of the iterative structure is expressed through loop constructs. \\
Few parameters
& \texttt{parameters\_mean} (0.76--1.00; 1.11--1.14)
& Little of the data passed between functions appears in parameter lists. \\
\bottomrule
\end{tabularx}
\end{table*}

\paragraph{Complexity concentrated in single functions.} Three of the four strongest failure signals come from metrics that describe the largest function of a program or the variation between functions, not the typical function. High values of \texttt{function\_\allowbreak tokens\_\allowbreak max}, \texttt{function\_\allowbreak tokens\_\allowbreak std}, and \texttt{ccn\_\allowbreak max} shift the predictions toward failure, and these features also show the largest differences in favor of failed samples in Figure~\ref{fig:global-shap}. For the token and cyclomatic-complexity families, the maximum and the standard deviation carry more importance than the mean and the median. The mean absolute SHAP value of \texttt{ccn\_\allowbreak max} (0.094) is almost three times that of \texttt{ccn\_\allowbreak median} (0.034) and more than four times that of \texttt{ccn\_\allowbreak mean} (0.021). This pattern describes programs in which at least one function is much larger and contains many more execution paths than the remaining functions. The failure-associated regime of \texttt{ccn\_\allowbreak max} starts at 24, more than twice the upper limit of 10 that McCabe proposed for a single module~\cite{mccabe1976complexity}, and reaches 971. The largest functions in the corresponding token regime contain between 1,119 and about 3.1 million lexical tokens. Transformations such as function inlining and control-flow flattening (Figure~\ref{fig:framework}) can produce such functions, because they move code from several functions into one function or place many basic blocks under a single dispatcher. For the LLM, such a function is a large unit whose statements, variables, and paths must be reconstructed consistently. Since the benchmark counts a reconstruction as successful only if all tests pass, a single error in this function that changes the tested behavior is sufficient for failure.

\paragraph{Dense branching and compound conditions.} \texttt{keyword\_\allowbreak if\_\allowbreak count} and \texttt{logical\_\allowbreak and\_\allowbreak count} are the second and third most important features by mean absolute SHAP value (Table~\ref{tab:shap}). High values of both shift the predictions toward failure, with failure-associated regimes of 11 to 44 \texttt{if} statements and 19 to 3,112 logical AND operators. \texttt{keyword\_\allowbreak case\_\allowbreak count} and \texttt{ccn\_\allowbreak std} are also more important for failed samples, although with smaller differences (Figure~\ref{fig:global-shap}). These metrics count the decisions in the code and the conditions that are combined within one decision. Cyclomatic complexity grows with the number of decision points~\cite{mccabe1976complexity}, so this property and the high \texttt{ccn\_\allowbreak max} values describe related aspects of the same decision structure. Each decision must be reproduced exactly in the reconstructed program, and a compound condition requires the LLM to recover every operand and the way the operands are combined. The benchmark programs also contain a hidden backdoor condition, which can be harder to locate and preserve when the code contains many other conditions. A plausible explanation for the association is therefore that the chance of at least one incorrectly reconstructed condition increases with the number of decisions in the code.

\paragraph{Few explicit loops and few parameters.} Two properties are associated with failure through low values. Programs with one to four \texttt{while} loops fall into a failure-associated regime, whereas more \texttt{while} loops shift the predictions toward success, and \texttt{keyword\_\allowbreak while\_\allowbreak count} has the largest difference in favor of successful samples in Figure~\ref{fig:global-shap}. Similarly, a low mean number of parameters per function is failure-associated, while higher values shift the predictions toward success. Loops and parameter lists make parts of the program structure explicit. A \texttt{while} loop states its iteration condition, and a parameter list states the inputs of a function. When these constructs are frequent, control flow and data flow are expressed through explicit program structure, which may remain recognizable in the decompiled code that the LLM receives. When they are rare, the control flow is expressed mainly through conditional statements, and the data passed between functions is less visible. \texttt{keyword\_\allowbreak return\_\allowbreak count} is also more important for successful samples, which fits this reading. \texttt{keyword\_\allowbreak goto\_\allowbreak count} shows the same tendency, although \texttt{goto} statements do not make the structure more explicit, so this association more likely reflects the output of specific transformations.

\paragraph{Program size and vocabulary.} Measures of total program size and of the operator and operand vocabulary are less informative. Apart from \texttt{preprocessor\_\allowbreak lines}, the program-size features have mean absolute SHAP values between 0.026 and 0.043, and the Halstead features between 0.024 and 0.060. In comparison, \texttt{ccn\_\allowbreak max}, the three token features, \texttt{keyword\_\allowbreak if\_\allowbreak count}, and \texttt{logical\_\allowbreak and\_\allowbreak count} reach values between 0.094 and 0.152. Correlated size metrics share their attribution, which lowers their individual values. Even so, the pattern indicates that the classifier separates failures more by how code and decisions are distributed within and across functions than by the total amount of code.

\paragraph{Preprocessor lines.} \texttt{preprocessor\_\allowbreak lines} has the highest mean absolute SHAP value, and low counts of 61 to 424 directive lines are failure-associated. Its importance is, however, similar for successful and failed samples (Figure~\ref{fig:global-shap}), and the metric counts preprocessor directives in the generated source instead of describing control flow or data flow. We therefore interpret it as an indicator of the form of the protected source file, which can differ between groups of programs and transformation outputs, rather than as a complexity property that the LLM must resolve. Through this feature, the classifier may partly recognize transformation-specific failure rates.

\paragraph{Failure profile.} The results describe a structural profile that the classifier associates with failed deobfuscation. Programs with this profile contain at least one function that is much larger than the others and has many independent paths, and their code contains many conditional statements and compound conditions. They also contain few explicit \texttt{while} loops and have few parameters per function. In contrast, programs whose code is distributed over functions of moderate size, with explicit loops, return statements, and parameters, are more often associated with successful reconstruction. This profile complements the priority ranking in Section~\ref{sec:hardening-priority}. Table~\ref{tab:hardening-priority} ranks the families by their importance for successful deobfuscation, whereas the failure profile is formed mainly by the token and cyclomatic-complexity features, whose importance is concentrated on failed samples.

\subsection{Security Interpretation}
The classifier does not replace direct reverse-engineering evaluation. It estimates, from static structural measurements, which samples are more likely to fail under the evaluated LLM-based analysis pipeline. In software-protection experiments, the model can be used as an empirical estimate of structural resistance. In malware analysis, the same prediction could be used to identify samples for which a different analysis workflow, a larger reasoning budget, or manual analysis may be required. Because a malware analyst has only the binary, this use requires structural measurements obtained from the binary or the decompiled code, which the present study does not evaluate. For software protection, the failure profile in Section~\ref{sec:failure-properties} indicates which structural properties were present when the evaluated pipeline failed. Protections that concentrate code and decisions in large, branch-dense functions with compound conditions are therefore candidates for further hardening experiments. The present results do not show that introducing these properties causes failure.

\subsection{Limitations and Threats to Validity}
\paragraph{Dataset dependence.} The corpus consists of small C programs protected with Tigress. The results may not transfer to large production binaries, C++, other compilers, packers, commercial virtualizers, or self-modifying malware.

\paragraph{Model dependence.} The deobfuscation labels are produced by a specific frontier LLM, (GPT 5.5), prompt, reasoning configuration, and tool setup. Changes to the model or analysis configuration can change the observed decision boundary. The results therefore describe the evaluated pipeline at a specific point in time rather than a fixed property of LLMs.

\paragraph{Decompiler dependence.}

We also evaluated Ghidra as an alternative decompiler.
However, its predictive performance was lower than
that obtained with Binja, with a mean balanced accuracy of 0.8196 and a failure PR-AUC of 0.8204, compared with 0.8660 and 0.8786 for Binja. We therefore focus our main
analysis on Binja. The reported results are specific to this configuration, and further evaluation is needed to determine whether the identified structural features and failure-associated patterns generalize to other decompilers. Although lower, the Ghidra values are well above the chance level of 0.5 for balanced accuracy and the failure prevalence of 27.57\% for PR-AUC, so the structural features also provide useful information in this setting. We did not analyze the reason for the difference. Because the structural features of a sample are identical in both settings, it stems from the deobfuscation outcomes.

\paragraph{Obfuscation configuration dependence.} The reported performance is aggregated over single-layer and two-layer obfuscation configurations, and two-layer samples form 94\% of the dataset. We did not evaluate individual transformation configurations separately. The results therefore do not show whether the predictive performance or the failure-associated regimes are stable across these configurations.

\paragraph{Feature extraction.} The structural complexity features are extracted from the obfuscated C source code rather than from the compiled binaries or decompiled representations. Therefore, the prediction method requires access to the protected source code or equivalent structural measurements. The results do not establish whether the same predictive performance can be achieved when only the binary is available.

\paragraph{Correlated features.} Several complexity metrics are mathematically related. SHAP can distribute attribution across correlated predictors. We therefore interpret feature families and stable value regimes in addition to individual feature rankings.

\paragraph{Sampling and leakage.} Our evaluation uses stratified random splits across the available obfuscated samples. Since multiple variants come from the same original C programs, related samples may appear in both the training and test sets. This may affect the reported performance, particularly when evaluating completely new source programs.

\paragraph{Synthetic oversampling.} {\emergencystretch=2em\relax The original Binja dataset contains 27.06\% failed and 72.94\% successful deobfuscation samples. To address this imbalance, we apply ADASYN only to the training data. We then use custom sampling to retain 90\% of the minority samples after ADASYN and randomly select an equal number of majority samples. This produces a balanced training set consisting of 50\% failures and 50\% successes. The test data remain unchanged to preserve the original class distribution. Our evaluation uses this single balancing strategy.\par}

\paragraph{Benchmark reuse.} This work reuses a previously constructed reverse-engineering benchmark~\cite{llmreverse2026}. Structural complexity features are extracted from the obfuscated programs and combined with the corresponding success and failure outcomes obtained from the binary deobfuscation experiments. The new contribution of this paper is to use these features to predict LLM deobfuscation failure and identify the structural properties associated with these outcomes using SHAP analysis.

\paragraph{Limitations in context.} As the limitations above state, this study cannot cover all LLM-based reverse-engineering and deobfuscation approaches, particularly because of the broad range of LLMs, their ongoing development, and the available decompilers. However, the results remain valid for the evaluated setting. To the best of our knowledge, they are the first results of this kind, and they provide a procedure for systematically identifying deobfuscation failures and weaknesses of LLMs in the future. Together with the benchmark that it reuses~\cite{llmreverse2026}, the study involves a considerable amount of data and context, and its detailed analysis yields an extensive and complex body of results to interpret. We therefore aim to extend the approach systematically into a complete tool or framework in the future.

\section{Conclusion}
In this paper, we investigated whether structural code complexity can help predict the failure of LLM-based deobfuscation. The central question was which properties of code prevent LLMs from deobfuscating it. We combined complexity measurements from obfuscated programs with their deobfuscation results and used machine learning to examine the relationship between program structure and the ability of an LLM to recover the original behavior. Our findings show that these structural measurements provide useful information for distinguishing between successful and failed deobfuscation attempts. The SHAP analysis helped us understand which features contribute most to these predictions. We found that features related to pre-processing, control flow, and function structure play an important role in the model's decisions. In particular, failed deobfuscation is associated with complexity that is concentrated in single functions. The failure-associated regimes contain programs whose largest function has at least 1,119 lexical tokens, whose most complex function has a cyclomatic complexity of at least 24, whose function sizes vary strongly, and whose code contains many conditional statements and logical conjunctions. Few \texttt{while} loops and few parameters per function are also associated with failure, whereas explicit loops, return statements, and parameters are more characteristic of successful reconstructions. Measures of total program size and of the Halstead vocabulary contribute less than these measures. In the evaluated benchmark, the concentration of code and decision logic in single functions is therefore more informative about LLM deobfuscation failure than the overall size of the program. These associations are the answer of this study to the central question. They do not show that the properties cause the failure. We also examined the importance and stability of different feature families to identify structural properties that could be useful for future studies on obfuscation resistance. Overall, this work shows that structural complexity analysis can provide another way to evaluate the resistance of obfuscated programs to LLM-assisted reverse engineering. Rather than relying only on the type of obfuscation applied, our approach considers the structural properties of individual programs. Future work will investigate whether modifying these properties can make protected programs more difficult for LLMs to deobfuscate successfully. Controlled experiments that vary the size, the number of paths, and the number of conditions of single functions while keeping the rest of the program unchanged can test whether the associations reported here reflect causal effects.


\clearpage
\appendix

\section{Open Science}
The artifacts of this study are available in an anonymous repository: {\Urlmuskip=0mu plus 1mu minus 1mu\relax\url{https://anonymous.4open.science/r/Predicting-LLM-Deobfuscation-Failure-C656/}}. The repository contains the merged dataset, the split seeds, the CatBoost experiments, and the SHAP analysis.

\section{Ethical Considerations}
This work analyzes software-protection and reverse-engineering techniques that can be used in both defensive and offensive settings. The experiments use purpose-built benchmark programs and controlled obfuscation transformations. We do not evaluate unauthorized access to third-party systems and do not deploy malware. The released artifacts are intended for reproducible measurement and should not include operational exploit material.

\begin{table*}[t]
\section{Structural Feature Definitions}
\label{app:feature-definitions}
\vspace{\baselineskip}
\centering
\caption{Definitions of the structural features used in the analysis.}
\label{tab:feature-definitions}
\footnotesize
\setlength{\tabcolsep}{3pt}

\begin{tabularx}{\linewidth}{
>{\raggedright\arraybackslash}p{0.22\textwidth}
>{\raggedright\arraybackslash}p{0.28\textwidth}
X}
\toprule
\textbf{Feature family} &
\textbf{Feature} &
\textbf{Details} \\
\midrule

Cyclomatic complexity
& \texttt{\detokenize{ccn_mean}}
& Mean cyclomatic complexity across functions. \\

Cyclomatic complexity
& \texttt{\detokenize{ccn_median}}
& Median cyclomatic complexity across functions. \\

Cyclomatic complexity
& \texttt{\detokenize{ccn_std}}
& Standard deviation of cyclomatic complexity across functions. \\

Cyclomatic complexity
& \texttt{\detokenize{ccn_min}}
& Minimum cyclomatic complexity among functions. \\

Cyclomatic complexity
& \texttt{\detokenize{ccn_max}}
& Maximum cyclomatic complexity among functions. \\

\midrule

Function size (NLOC)
& \texttt{\detokenize{function_nloc_mean}}
& Mean number of non-comment lines across functions. \\

Function size (NLOC)
& \texttt{\detokenize{function_nloc_median}}
& Median number of non-comment lines across functions. \\

Function size (NLOC)
& \texttt{\detokenize{function_nloc_std}}
& Standard deviation of non-comment line counts across functions. \\

Function size (NLOC)
& \texttt{\detokenize{function_nloc_min}}
& Minimum number of non-comment lines among functions. \\

Function size (NLOC)
& \texttt{\detokenize{function_nloc_max}}
& Maximum number of non-comment lines among functions. \\

\midrule

Function tokens
& \texttt{\detokenize{function_tokens_mean}}
& Mean number of lexical tokens across functions. \\

Function tokens
& \texttt{\detokenize{function_tokens_median}}
& Median number of lexical tokens across functions. \\

Function tokens
& \texttt{\detokenize{function_tokens_std}}
& Standard deviation of token counts across functions. \\

Function tokens
& \texttt{\detokenize{function_tokens_min}}
& Minimum token count among functions. \\

Function tokens
& \texttt{\detokenize{function_tokens_max}}
& Maximum token count among functions. \\

\midrule

Function parameters
& \texttt{\detokenize{parameter_count_total}}
& Total number of function parameters in the program. \\

Function parameters
& \texttt{\detokenize{parameters_mean}}
& Mean number of parameters across functions. \\

Function parameters
& \texttt{\detokenize{parameters_median}}
& Median number of parameters across functions. \\

Function parameters
& \texttt{\detokenize{parameters_std}}
& Standard deviation of parameter counts across functions. \\

Function parameters
& \texttt{\detokenize{parameters_min}}
& Minimum parameter count among functions. \\

Function parameters
& \texttt{\detokenize{parameters_max}}
& Maximum parameter count among functions. \\

\midrule

Function length
& \texttt{\detokenize{function_length_mean}}
& Mean extracted function length across functions. \\

Function length
& \texttt{\detokenize{function_length_median}}
& Median extracted function length across functions. \\

Function length
& \texttt{\detokenize{function_length_std}}
& Standard deviation of function lengths across functions. \\

Function length
& \texttt{\detokenize{function_length_min}}
& Minimum extracted function length among functions. \\

Function length
& \texttt{\detokenize{function_length_max}}
& Maximum extracted function length among functions. \\

\midrule

Halstead
& \texttt{\detokenize{halstead_length}}
& Total number of operator and operand occurrences. \\

Halstead
& \texttt{\detokenize{halstead_vocab}}
& Number of distinct operators and operands. \\

Halstead
& \texttt{\detokenize{halstead_volume}}
& Halstead volume derived from program length and vocabulary. \\

Halstead
& \texttt{\detokenize{halstead_distinct_operators}}
& Number of distinct operators. \\

Halstead
& \texttt{\detokenize{halstead_distinct_operands}}
& Number of distinct operands. \\

Halstead
& \texttt{\detokenize{halstead_total_operators}}
& Total number of operator occurrences. \\

Halstead
& \texttt{\detokenize{halstead_total_operands}}
& Total number of operand occurrences. \\

\midrule

Program size
& \texttt{\detokenize{physical_lines}}
& Total number of physical lines in the program. \\

Program size
& \texttt{\detokenize{nonempty_lines}}
& Number of non-empty lines. \\

Program size
& \texttt{\detokenize{blank_lines}}
& Number of blank lines. \\

Program size
& \texttt{\detokenize{preprocessor_lines}}
& Number of preprocessor-directive lines. \\

Program size
& \texttt{\detokenize{comment_only_lines_approx}}
& Approximate number of lines containing only comments. \\

Program size
& \texttt{\detokenize{characters}}
& Total number of characters in the program. \\

Program size
& \texttt{\detokenize{bytes_utf8}}
& Program size measured in UTF-8 bytes. \\

\midrule

Control flow and logical
& \texttt{\detokenize{keyword_if_count}}
& Number of \texttt{if} constructs. \\

Control flow and logical
& \texttt{\detokenize{keyword_else_count}}
& Number of \texttt{else} constructs. \\

Control flow and logical
& \texttt{\detokenize{keyword_for_count}}
& Number of \texttt{for} loops. \\

Control flow and logical
& \texttt{\detokenize{keyword_while_count}}
& Number of \texttt{while} loops. \\

Control flow and logical
& \texttt{\detokenize{keyword_do_count}}
& Number of \texttt{do} constructs. \\

Control flow and logical
& \texttt{\detokenize{keyword_switch_count}}
& Number of \texttt{switch} constructs. \\

Control flow and logical
& \texttt{\detokenize{keyword_case_count}}
& Number of \texttt{case} labels. \\

Control flow and logical
& \texttt{\detokenize{keyword_goto_count}}
& Number of \texttt{goto} statements. \\

Control flow and logical
& \texttt{\detokenize{keyword_return_count}}
& Number of \texttt{return} statements. \\

Control flow and logical
& \texttt{\detokenize{keyword_break_count}}
& Number of \texttt{break} statements. \\

Control flow and logical
& \texttt{\detokenize{keyword_continue_count}}
& Number of \texttt{continue} statements. \\

Control flow and logical
& \texttt{\detokenize{logical_and_count}}
& Number of logical AND (\texttt{\&\&}) operators. \\

Control flow and logical
& \texttt{\detokenize{logical_or_count}}
& Number of logical OR (\texttt{||}) operators. \\

Control flow and logical
& \texttt{\detokenize{ternary_question_count}}
& Number of ternary conditional operators. \\

\midrule

Structural nesting
& \texttt{\detokenize{max_brace_nesting}}
& Maximum observed brace-nesting depth. \\

Structural nesting
& \texttt{\detokenize{avg_open_brace_nesting}}
& Average brace-nesting depth across the program. \\

\bottomrule
\end{tabularx}
\end{table*}

\clearpage
\section{Complexity After Obfuscation and After Deobfuscation}
\label{app:deobfuscation-complexity}

We compare three versions of each program to test whether the code reconstructed by the LLM is less complex than the obfuscated code from which it was recovered. The unobfuscated version is the output of the Tigress identity transformation of the source program, the obfuscated version is the protected source of the sample, and the deobfuscated version is the C code returned by the LLM. All versions are measured with the structural metrics of Table~\ref{tab:features} (Appendix~\ref{app:feature-definitions}). Here, \texttt{\detokenize{cyclomatic}} denotes the sum of the cyclomatic complexities of all functions, and \texttt{\detokenize{func_num}} denotes the number of functions. Because the LLM writes C code in a different form than Tigress, we also measure the LLM reconstruction of the unobfuscated binary of each program, which we call the reconstructed baseline. The analysis covers the 12,332 obfuscated Binja samples of the classification dataset, which belong to 40 programs.

\begin{figure*}[t]
\centering
\includegraphics[width=\textwidth]{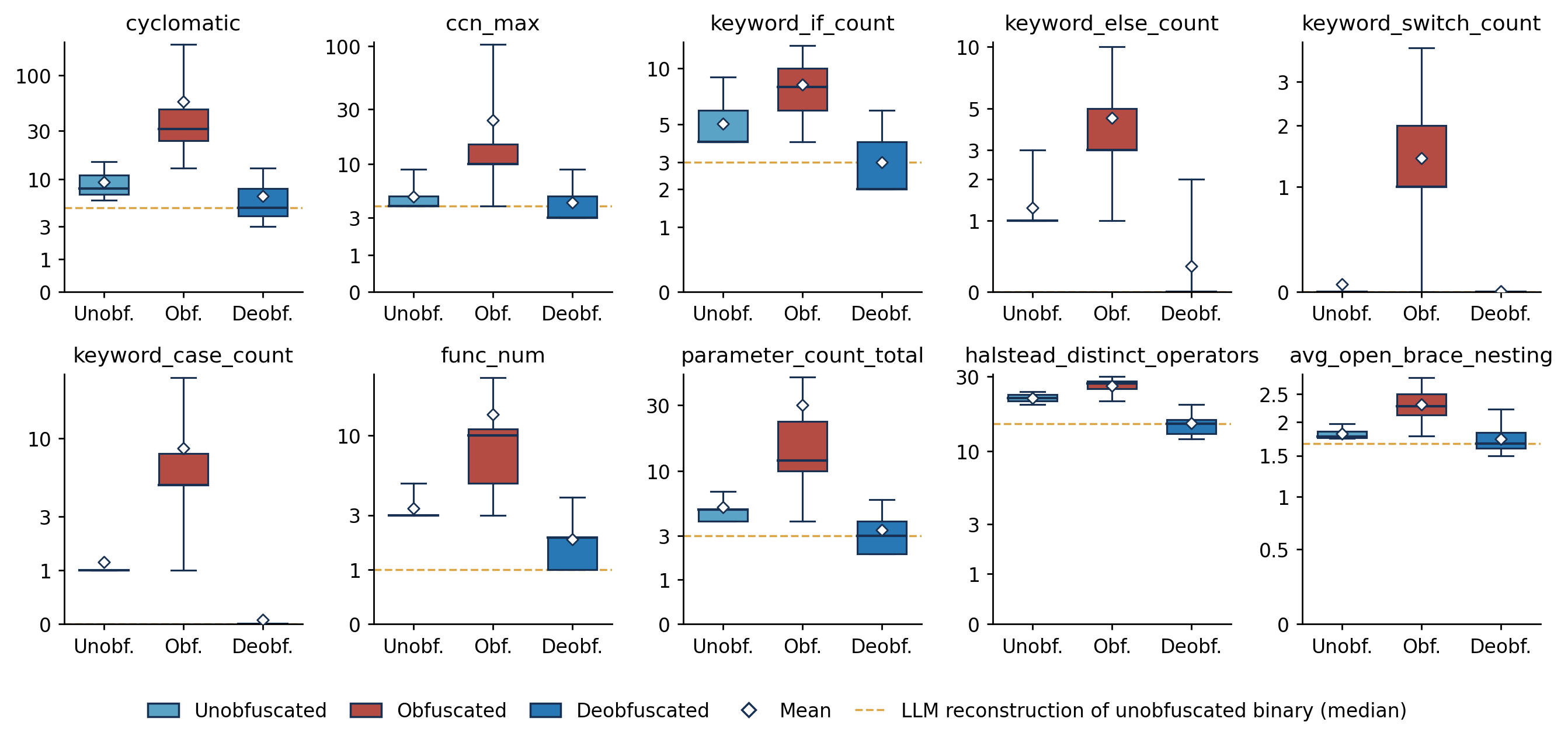}
\Description{Ten panels with boxplots, one panel per metric. Each panel compares the unobfuscated, the obfuscated and the deobfuscated code. A dashed line marks the median of the LLM reconstruction of the unobfuscated binary.}
\caption{Distribution of the reported metrics for the unobfuscated, obfuscated, and deobfuscated code (Binja). Boxes show the quartiles, whiskers the 5th and 95th percentiles, and diamonds the means. The dashed line marks the median of the LLM reconstruction of the unobfuscated binary. The vertical axes use a logarithmic scale of the value plus one.}
\label{fig:deobfuscation-complexity}
\end{figure*}

We report the metrics that increase after obfuscation in at least 80\% of the samples, decrease after deobfuscation in at least 80\% of the samples, and differ by at most a factor of two between the unobfuscated version and the reconstructed baseline (median over programs, after adding one to both values). The last condition excludes whole-file measures such as \texttt{\detokenize{physical_lines}}, \texttt{\detokenize{characters}}, \texttt{\detokenize{halstead_length}}, and \texttt{\detokenize{halstead_volume}}, which are much lower in any LLM-written code, with or without obfuscation. For example, the Tigress output of the unobfuscated programs has a median of 3,265 physical lines, whereas the LLM reconstructions of the same binaries have a median of 34.5. Ten metrics meet all three conditions (Table~\ref{tab:deobfuscation-complexity} and Figure~\ref{fig:deobfuscation-complexity}).

For \texttt{\detokenize{cyclomatic}}, the mean rises from 9.37 in the unobfuscated programs to 56.4 after obfuscation and falls to 6.68 after deobfuscation, compared with 6.36 for the reconstructed baseline. The mean of \texttt{\detokenize{ccn_max}} rises from 4.93 to 23.9 and falls to 4.34, and the mean of \texttt{\detokenize{func_num}} rises from 3.36 to 13.5 and falls to 1.94. At the program level, the median obfuscated value exceeds the unobfuscated value in all 40 programs for every reported metric, and the median deobfuscated value is lower than the median obfuscated value in at least 39 of the 40 programs (one-sided Wilcoxon signed-rank tests over programs, Holm-adjusted $p < 10^{-7}$). With Ghidra as decompiler (12,358 obfuscated samples), the same procedure selects the same ten metrics, and the mean of \texttt{\detokenize{cyclomatic}} rises from 9.36 to 56.5 and falls to 6.79.

The decrease also holds for the successful reconstructions, which pass all functional tests and the backdoor test. In these 8,990 samples, deobfuscation lowers \texttt{\detokenize{cyclomatic}} in 99.7\% of the cases and every reported metric in at least 78.4\% of the cases. For the eight metrics with a nonzero baseline mean, the mean of the successful reconstructions differs from the baseline mean by less than 25\%. For \texttt{\detokenize{keyword_switch_count}} and \texttt{\detokenize{keyword_case_count}}, the baseline mean is zero and the means of the successful reconstructions are below 0.01. Failed reconstructions are also less complex than the obfuscated code (\texttt{\detokenize{cyclomatic}} decreases in 99.9\% of them), so a lower complexity alone does not show that a reconstruction is correct. Together with the execution tests, the results indicate that the successful reconstructions remove the complexity that the obfuscation added and reach the complexity level that the LLM produces for the unobfuscated binaries.

\begin{table*}[t]
\centering
\caption{Complexity of the unobfuscated, obfuscated, and deobfuscated code (Binja, 12,332 obfuscated samples from 40 programs). Values are means with medians in parentheses. The baseline is the LLM reconstruction of the unobfuscated binary of the same program. Increase is the share of samples in which obfuscation increased the metric, and Decrease is the share in which deobfuscation decreased it, for all samples and for successful reconstructions. A metric that is zero after obfuscation cannot decrease.}
\label{tab:deobfuscation-complexity}
\small
\setlength{\tabcolsep}{3pt}
\begin{tabularx}{\linewidth}{Xccccrrr}
\toprule
 & \multicolumn{4}{c}{\textbf{Mean (median)}} & \multicolumn{3}{c}{\textbf{Share of samples (\%)}} \\
\cmidrule(lr){2-5}\cmidrule(l){6-8}
\textbf{Metric} & \textbf{Unobfuscated} & \textbf{Obfuscated} & \textbf{Deobfuscated} & \textbf{Baseline} & \textbf{Increase} & \textbf{Decrease} & \textbf{Decrease, successful} \\
\midrule
\texttt{\detokenize{cyclomatic}} & 9.37 (8) & 56.4 (31) & 6.68 (5) & 6.36 (5) & 95.1 & 99.8 & 99.7 \\
\texttt{\detokenize{ccn_max}} & 4.93 (4) & 23.9 (10) & 4.34 (3) & 4.67 (4) & 85.1 & 90.5 & 87.9 \\
\texttt{\detokenize{keyword_if_count}} & 5.04 (4) & 8.21 (8) & 3.01 (2) & 3.04 (3) & 82.7 & 98.7 & 98.5 \\
\texttt{\detokenize{keyword_else_count}} & 1.27 (1) & 4.48 (3) & 0.29 (0) & 0.24 (0) & 84.8 & 97.7 & 98.3 \\
\texttt{\detokenize{keyword_switch_count}} & 0.05 (0) & 1.42 (1) & 0.003 (0) & 0 (0) & 80.2 & 81.1 & 78.4 \\
\texttt{\detokenize{keyword_case_count}} & 1.23 (1) & 8.63 (5) & 0.06 (0) & 0 (0) & 80.2 & 99.8 & 100.0 \\
\texttt{\detokenize{func_num}} & 3.36 (3) & 13.5 (10) & 1.94 (2) & 1.70 (1) & 82.0 & 98.7 & 99.3 \\
\texttt{\detokenize{parameter_count_total}} & 5.25 (5) & 30.1 (12) & 3.39 (3) & 3.15 (3) & 83.2 & 98.5 & 99.0 \\
\texttt{\detokenize{halstead_distinct_operators}} & 21.9 (22) & 26.3 (27) & 15.1 (15) & 15.0 (15) & 91.1 & >99.9 & >99.9 \\
\texttt{\detokenize{avg_open_brace_nesting}} & 1.82 (1.77) & 2.30 (2.27) & 1.74 (1.67) & 1.80 (1.67) & 92.9 & 91.4 & 89.7 \\
\bottomrule
\end{tabularx}
\end{table*}

\end{document}